\documentclass[11pt,a4paper]{article}
\usepackage[margin=26mm]{geometry}
\usepackage{amsmath,amssymb,amsthm,mathtools,booktabs,microtype,float,placeins}
\usepackage[T1]{fontenc}
\usepackage{lmodern}
\usepackage{graphicx}
\usepackage{tikz}
\usetikzlibrary{arrows.meta}
\usepackage[ruled,vlined,linesnumbered]{algorithm2e}
\DontPrintSemicolon
\usepackage[hidelinks,hypertexnames=false]{hyperref}
\hypersetup{
  pdftitle={Improved Approximation Algorithms for Two Spanning Tree Problems},
  pdfauthor={Zhenrui Zhang and An Zhang}
}
\newcommand{\OPT}{\mathrm{OPT}}
\newcommand{\OPTint}{\OPT_{\mathrm{int}}}
\newcommand{\OPTleaf}{\OPT_{\mathrm{leaf}}}
\newcommand{\OPTLP}{\OPT_{\mathrm{LP}}}
\let\originalPr\Pr
\renewcommand{\Pr}{\originalPr\nolimits}

\theoremstyle{plain}
\newtheorem{theorem}{Theorem}
\newtheorem{lemma}{Lemma}
\newtheorem{proposition}{Proposition}
\newcommand{\restatedlemmahead}{}
\newtheorem*{restatedlemmatext}{\restatedlemmahead}

\theoremstyle{remark}
\newtheorem{remark}{Remark}

\title{Improved Approximation Algorithms for Two Spanning Tree Problems}
\author{Zhenrui Zhang\thanks{School of Mathematical Sciences, Hangzhou Dianzi University, Hangzhou 310018, China. Email adresses: \texttt{\{264070203,anzhang\}@hdu.edu.cn}} \and An Zhang$^\ast$\thanks{Corresponding author.} }

\begin{document}
\maketitle

\begin{abstract}
We present deterministic approximation algorithms for two spanning tree
problems on connected undirected graphs, improving upon the previous
$1/2$-approximation for both. For Maximum Weight Internal Spanning Tree
with nonnegative vertex weights, we obtain a
$7/10$-approximation algorithm. For Maximum Leaf Spanning Tree, we
obtain a $(2/3+\epsilon)$-approximation algorithm.
For the first problem, we optimize a concave function of the fractional
degrees and use a maximum-entropy rounding scheme on a sparse support
with the same degrees. For the second, we round a fractional cover by
small rooted trees via a random ordering of
the trees followed by cycle repair. To exceed the local $2/3$ bound, we compare
additional trees obtained from high-degree vertices, short cycles, and a
large-girth leaf bound. Both rounding schemes are derandomized
by the method of conditional expectations.
\end{abstract}

\section{Introduction}
\label{sec:introduction}

Let $G=(V,E)$ be a connected simple undirected graph with $n$ vertices
and $m$ edges, and let $\mathcal T(G)$ denote its spanning trees. We
study how much vertex weight a spanning tree can place on internal
vertices and how many leaves a spanning tree can have. The dependence of
each objective on the tree degrees determines which fractional solution
we round.

\subsection{Main Results and Prior Work}
\label{sec:results}

For $T\in\mathcal T(G)$, write $I(T)=\{v\in V:\deg_T(v)\ge2\}$ for
its internal vertices and $L(T)=\{v\in V:\deg_T(v)=1\}$ for its leaves.
In \emph{Maximum Weight Internal Spanning Tree} (MWIST), each vertex
$v$ has a nonnegative weight $w_v$, and the objective is to maximize
$w(I(T))=\sum_{v\in I(T)}w_v$. In an optical communication network,
internal sites can relay traffic, so MWIST can model the total value of
relay sites in a tree topology~\cite{SW08}. In \emph{Maximum Leaf Spanning Tree}
(MLST), the objective is to maximize $|L(T)|$. We denote these optima by
$\OPTint$ and $\OPTleaf$, respectively.

With unit weights, MWIST is \emph{Maximum Internal Spanning Tree} (MIST).
For $n\ge2$, MIST and MLST maximize opposite sides of the same partition,
since $|I(T)|=n-|L(T)|$. A tree with exactly $n-2$ internal vertices is
a Hamiltonian path and conversely, so MIST is NP-hard.
For MIST, Li and Zhu~\cite{LZ14} used a
maximum path--cycle cover, and Chen et al.~\cite{CHGW17,CHGW18} obtained a
$13/17$-approximation. For general vertex weights, Knauer and
Spoerhase~\cite{KS15} gave a $1/(3+\varepsilon)$-approximation by
local search. Chen et al.~\cite{CLWCW19} obtained a $1/2$-approximation
using maximum-weight matching and a $7/12$-approximation on claw-free
graphs. Our first result improves the general vertex-weighted bound.

\begin{theorem}[Maximum Weight Internal Spanning Tree]
\label{thm:main}
For every connected simple undirected graph with nonnegative rational vertex
weights, a deterministic polynomial-time algorithm returns a spanning
tree $T$ satisfying
\[
  w(I(T))\ \ge\ \tfrac7{10}\OPTint .
\]
\end{theorem}

For MLST, Lu and Ravi~\cite{LR92} used local improvements to obtain a
$1/3$-approximation and later gave a near-linear-time algorithm with
the same guarantee~\cite{LR98}. Solis-Oba~\cite{SolisOba98} raised the
ratio to $1/2$ with a linear-time algorithm~\cite{SolisOba17}. Liao and
Lu~\cite{LL23} later obtained the same guarantee with a simpler
linear-time algorithm. On cubic graphs, Bonsma and Zickfeld~\cite{BZ11}
obtained a $2/3$-approximation. Our second result exceeds $2/3$ on general graphs.

\begin{theorem}[Maximum Leaf Spanning Tree]
\label{thm:mlst}
For every connected simple undirected graph, a deterministic algorithm returns
a spanning tree $T$ with
\[
 |L(T)|\ge \bigl(\tfrac23+\varepsilon_0\bigr)\OPTleaf,
 \qquad \varepsilon_0=2.5\times10^{-8}.
\]
Its running time is $n^{O(B)}$ for the fixed constant $B=10^{18}$.
\end{theorem}

\subsection{Technical Overview}
\label{sec:overview}

On a tree with $n\ge2$, vertex $v$ contributes
$\min\{1,\deg_T(v)-1\}$ to the internal count. This function is concave
in the degree. Its two affine upper bounds give a linear relaxation for
MWIST over the spanning tree polytope. For MLST, the degree sum identity
instead gives
\[
  |L(T)|=2+\sum_{v\in V}\max\{0,\deg_T(v)-2\}\qquad(n\ge2).
\]
This expression is convex in the degrees. Its maximum over the spanning
tree polytope is attained at an integral extreme point, so maximizing it
over fractional degrees still solves the original MLST problem. Our MLST algorithm
instead uses a fractional cover by small rooted trees that records
groups of children at a common parent.

\paragraph{MWIST: rounding a fractional spanning tree.}
Section~\ref{mw:concave} replaces the piecewise-linear function of the
fractional degree by a smooth concave function. Among fractional trees
with the resulting vertex degrees, we choose an extreme point and
restrict rounding to its positive support. Section~\ref{mw:rounding}
chooses edge parameters so that the resulting product-form tree
distribution approximates the edge marginals on this support.
This construction follows the maximum-entropy approach to fair
allocation~\cite{AS07} and to the asymmetric~\cite{AGMOS10},
graphic~\cite{OGSS11}, and metric~\cite{KKOG21} traveling salesman problems.

For $n\ge3$, a vertex degree has the distribution of one plus a sum of
independent Bernoulli variables. At a vertex with $r$ incident support
edges, at most $r-1$ of these variables have positive mean. We retain this
local count, rather than use $n-2$ at every vertex. Section~\ref{mw:guarantee}
combines the resulting bounds using the sparsity of the support and uses
the weighted Matrix--Tree theorem to preserve the expected internal
weight at each deletion or contraction.

\paragraph{MLST: rounding a rooted-tree cover.}
On graphs with a vertex of degree at least three, shortening long
degree-two chains preserves $\OPTleaf$ and leaves $O(\OPTleaf)$ vertices.
We also apply the diamond and blossom reductions of Bonsma and Zickfeld~\cite{BZ07}.
Section~\ref{ml:pieces} splits the children of each parent of a rooted
tree into groups and keeps each group in one piece. The LP records
both the children beyond the first and the additional children beyond the
second, and the algorithm tries each possible root.

Section~\ref{ml:round} orders the pieces by the first rings of
independent clocks with rates equal to their masses. Each nonroot vertex
takes its parent from the first piece that covers it. Suppose a piece of
mass $1/2$ offers two children to $v$, each also covered by a different
competitor of mass $1/2$ offering another parent. The piece retains both
children exactly when its clock rings first among the three, with
probability $1/3$. Its LP contribution is $1/2$, giving a local ratio
of $2/3$ (Remark~\ref{rem:mlst-tight}). When distinct pieces each supply
a child to $v$, one- and two-witness events capture this additional
branching and yield the $2/3$ coefficient in Lemma~\ref{ml:ordinary-score}.

Each directed cycle contains a vertex that appears as a piece root
before any piece covers it. Counting these vertices bounds the loss from
cycle removal, and conditional expectations preserve the resulting leaf bound.

Section~\ref{ml:gain} constructs additional candidate trees. On the reduced graph we give additional
credit to branches at high-degree vertices. On the core graph we use
triangles and squares in two ways: favor solutions that use few of
their vertices as parents, or contract the cycles and retain the
attachment edges for expansion. A separate construction uses a
large-girth leaf bound when few short cycles remain. The algorithm
constructs the candidates without knowing which case holds, expands
them to spanning trees, and returns the one with the most leaves.

Sections~\ref{mw:concave}--\ref{mw:guarantee} treat MWIST and
Sections~\ref{ml:pieces}--\ref{ml:gain} treat MLST, with deferred proofs
in Appendices~\ref{mw:appendix} and~\ref{ml:app}.

\clearpage
\section{Fractional Relaxation for MWIST}\label{mw:concave}

For $n\le2$, the unique spanning tree of $G$ has no internal vertices and is optimal.
For $n\ge3$, we first give the integer formulation and its linear relaxation.
We then change the objective on the same spanning tree polytope to select the
fractional point used for rounding.

\subsection{LP Relaxation}

For MWIST, assume $n\ge3$ and write $m=|E|$.
Let $\delta(v)$ be the edges incident to $v$ and $E(U)$ the edges with both
endpoints in $U\subseteq V$. For an edge vector $z$ and $S\subseteq E$,
write $z(S)=\sum_{e\in S}z_e$. We add a graph subscript to
$\delta(v)$ and $E(U)$ when the graph is not clear from the argument.

In the integer program, $z_e$ selects edge $e$ and $x_v$ records whether
$v$ contributes its weight to the objective. The edge constraints select
a spanning tree, and the degree constraint permits a contribution only
from an internal vertex.
\begin{alignat}{2}
  \max\quad & \sum_{v\in V}w_v x_v
    \tag{IP}\label{eq:ip}\\
  \text{s.t.}\quad & z(E)=n-1,
    \label{eq:ip-size}\\
  & z(E(U))\le |U|-1
    &\qquad &(\varnothing\ne U\subsetneq V),
    \label{eq:ip-forest}\\
  & x_v\le z(\delta(v))-1
    &&(v\in V),
    \label{eq:ip-degree}\\
  & z_e,x_v\in\{0,1\}
    &&(e\in E,\ v\in V).
    \label{eq:ip-binary}
\end{alignat}

Let $\chi^T\in\{0,1\}^E$ be the edge incidence vector of $T$. By
Edmonds' characterization~\cite{Edmonds71}, the spanning tree polytope
$P_{\mathrm{ST}}(G)=\operatorname{conv}\{\chi^T:T\in\mathcal{T}(G)\}$
consists of the nonnegative vectors satisfying \eqref{eq:ip-size} and
\eqref{eq:ip-forest}. Allowing every edge vector in this polytope gives
the relaxation
\begin{alignat}{2}
  \max\quad & \sum_{v\in V}w_v x_v
    \tag{LP}\label{eq:lp}\\
  \text{s.t.}\quad & z\in P_{\mathrm{ST}}(G),
    \label{eq:lp-polytope}\\
  & x_v\le z(\delta(v))-1
    &\qquad &(v\in V),
    \label{eq:lp-degree}\\
  & 0\le x_v\le 1
    &&(v\in V).
    \label{eq:lp-box}
\end{alignat}

\begin{proposition}[IP Exactness and LP Upper Bound]
\label{prop:lp}
The optimum of \eqref{eq:ip} equals $\OPTint$.
Program \eqref{eq:lp} can be solved exactly in deterministic
polynomial time, and its optimal value $\OPTLP$ satisfies $\OPTLP\ge\OPTint$.
\end{proposition}

\begin{proof}
For binary $z$, \eqref{eq:ip-forest} precludes cycles on proper vertex
subsets, and \eqref{eq:ip-size} precludes a cycle through all $n$ vertices.
The selected edges therefore form a spanning tree $T$.
By \eqref{eq:ip-degree}, each vertex with $x_v=1$ is internal in $T$,
so nonnegativity of the weights gives $\sum_v w_vx_v\le w(I(T))\le\OPTint$.

Conversely, for any spanning tree $T$, take $z=\chi^T$, set $x_v=1$ on
$I(T)$, and set $x_v=0$ elsewhere. Every nonempty proper vertex subset
induces a forest, and $z(\delta(v))=\deg_T(v)$ for every vertex.
Thus \eqref{eq:ip-size}--\eqref{eq:ip-binary} hold and the objective is
$w(I(T))$. The same assignment is feasible in \eqref{eq:lp}, proving
$\OPTLP\ge\OPTint$.

Minimum-cut computations give polynomial-time separation over the
spanning tree polytope~\cite{Edmonds71,GLS88}. The remaining constraints
can be checked directly, so the ellipsoid method solves \eqref{eq:lp}
in deterministic polynomial time~\cite{GLS88}.
\end{proof}

Set the weight of each
degree-one vertex of $G$ to zero, since it is a leaf in every tree.
If the remaining total is zero, return any tree. Scale the remaining
weights to sum to one. Two distinct edges incident with a positive-weight
vertex form a forest and can be extended to a spanning tree.
Consequently $\OPTint\ge\max_v w_v\ge1/n$ after scaling.

\subsection{Degree Objective}

For $z\in P_{\mathrm{ST}}(G)$, write $s_v(z)=z(\delta(v))-1$ for the
excess degree at $v$. For fixed $z$, maximizing over the vertex variables
in \eqref{eq:lp} gives $\sum_v w_v\min\{1,s_v(z)\}$.
Once $s_v(z)$ reaches one, further increases do not affect the LP
objective. To choose the fractional tree to round, we keep the same
feasible edge vectors and replace the capped term by an increasing
concave function with strictly positive derivative:
\[
 \phi(s)=1-\mathrm{e}^{-s-s^2/2},
 \qquad F(z)=\sum_{v\in V}w_v\phi\bigl(s_v(z)\bigr).
\]
We do not need an exact maximizer of $F$. Put $\delta=1/(100000n)$
and compute
$z\in P_{\mathrm{ST}}(G)$ with
\begin{equation}
 \max_{u\in P_{\mathrm{ST}}(G)}\nabla F(z)\cdot(u-z)\le\delta .
 \label{mw:stationary}
\end{equation}
The maximum in \eqref{mw:stationary} is a maximum-weight spanning tree
computation; Appendix~\ref{mw:precision} uses it to find $z$.

To compare $F(z)$ with the integer optimum, note that
$\phi'(s)=(1+s)\mathrm{e}^{-s-s^2/2}$ and
$\phi''(s)=-s(s+2)\mathrm{e}^{-s-s^2/2}$. Thus $\phi$ is increasing
and concave, $0\le\phi'(s)\le1$, and $0\le\phi(s)\le\min\{s,1\}$.
In an optimal tree $T^*$ every internal vertex has excess degree at
least one, so $F(\chi^{T^*})\ge\phi(1)\OPTint$. By concavity,
$F(\chi^{T^*})-F(z)\le\nabla F(z)\cdot(\chi^{T^*}-z)\le\delta$.
Consequently
\begin{equation}
 F(z)\ge \bigl(1-\mathrm{e}^{-3/2}\bigr)\OPTint-\delta .
 \label{mw:integer}
\end{equation}
\section{Sparse Tree Rounding}\label{mw:rounding}

We now choose the edges on which to round. Two fractional trees with
the same vertex degrees have the same objective $F$ and the same
gradient. Of these trees we choose an extreme point: its positive edges
form a sparse graph, and only these edges can occur in the output.

\subsection{Degree-Preserving Supports}

For the point $z$ from Section~\ref{mw:concave}, write
$\mu_v=z(\delta_G(v))$ and $s_v=\mu_v-1$. To preserve the quantities
that enter \eqref{mw:stationary}, select an extreme point $\bar z$ of
\[
 Q(\mu)=\{u\in P_{\mathrm{ST}}(G): u(\delta_G(v))=\mu_v \text{ for every }v\}.
\]
Its positive support $H=(V,\{e:\bar z_e>0\})$ is connected because $\bar z$ is a
convex combination of trees supported on $H$. Write $r_v=\deg_H(v)$
and $m_H=|E(H)|$.

\begin{lemma}[Support sparsity]\label{mw:sparse}
For every $U\subseteq V$ with $|U|\ge2$,
$|E_H(U)|\le 2|U|-2$.
\end{lemma}

Appendix~\ref{mw:support} proves Lemma~\ref{mw:sparse} by counting
independent tight constraints on the columns of $E_H(U)$. The same
appendix gives a polynomial-time construction of $\bar z$.

In what follows the sampler runs on the support graph $H$ with $m_H$
edges; its target vector is $\bar z$. The weighted tree masses used by
the sampler will also give the conditional expectations in
Section~\ref{mw:guarantee}.

\subsection{Tree Weights and Matrix--Tree}
\label{sec:tree-law}

Assign a positive parameter $\lambda_e$ to each edge. We retain the
identities and parameters of parallel edges throughout.
For a multigraph $J$ and an edge $e$, write $J-e$ for deletion and $J/e$
for contraction. Contraction identifies the endpoints of $e$ and discards
$e$ and all resulting self-loops.
Write $\mathcal{T}(J)$ for the spanning trees of $J$. Each
$T\in\mathcal{T}(J)$ has weight $W_\lambda(T)=\prod_{e\in T}\lambda_e$,
and their total mass is $M_\lambda(J)=\sum_{T'\in\mathcal{T}(J)}W_\lambda(T')$.
The target distribution on $H$ is
\[
\Pr_\lambda[T]=\frac{W_\lambda(T)}{M_\lambda(H)}
\qquad (T\in\mathcal{T}(H)).
\]
For any $r\in V(J)$, the weighted Matrix--Tree
theorem~\cite{Kirchhoff47,Chaiken82} gives
\begin{equation}
M_\lambda(J)=\det L_\lambda^{(r)}(J),
\label{eq:matrix-tree}
\end{equation}
where $L_\lambda^{(r)}(J)$ is obtained from the weighted Laplacian
$L_\lambda(J)$ by deleting row and column $r$. The full Laplacian has entries
\[
\bigl(L_\lambda(J)\bigr)_{u,v}=
\begin{dcases}
  \sum_{e\in\delta_J(u)}\lambda_e, & \text{if } u=v,\\[1.2ex]
  -\sum_{e\in E_J(u,v)}\lambda_e, & \text{if } u\ne v,
\end{dcases}
\]
where $\delta_J(u)$ and $E_J(u,v)$ denote the edges of $J$ incident to
$u$ and between $u$ and $v$, respectively.
By convention, $M_\lambda(J)=0$ if $J$ is disconnected
and $M_\lambda(J)=1$ if $|V(J)|=1$.

For any edge $e\in E(J)$, contraction maps the spanning trees containing
$e$ bijectively to the spanning trees of $J/e$. The other trees are
precisely those of $J-e$, so
\begin{equation}
M_\lambda(J)=\lambda_e M_\lambda(J/e)+M_\lambda(J-e).
\label{eq:delete-contract}
\end{equation}
When $M_\lambda(J)>0$, assign each tree $T$ of $J$ probability
$W_\lambda(T)/M_\lambda(J)$. Summing over trees containing $e$ gives
\begin{equation}
q_e(J;\lambda)=\frac{\lambda_e M_\lambda(J/e)}{M_\lambda(J)}.
\label{eq:tree-marginal}
\end{equation}
Every tree of $H$ has $n-1$ edges, so summing its weight once per edge gives
\[
  \sum_{e\in E(H)}\lambda_e M_\lambda(H/e)=(n-1)M_\lambda(H).
\]
If $e$ is a bridge of connected $J$, then $J-e$ is disconnected and
$M_\lambda(J-e)=0$. By \eqref{eq:delete-contract},
$M_\lambda(J)=\lambda_e M_\lambda(J/e)$, so $q_e(J;\lambda)=1$.

\subsection{Parameter Updates}
\label{sec:marginal-matching}

Algorithm~\ref{alg:match} adjusts the parameters until each edge marginal
$q_e(H;\lambda)$ is within $\tau$ of $\bar z_e$. An update increases the parameter
of an edge whose marginal is too small and decreases it when the marginal is
too large. Set
\begin{equation}
\tau=\frac{\delta}{m_H},\qquad s=\frac{\tau}{2}.
\label{eq:tolerance}
\end{equation}

\begin{algorithm}[H]
  \caption{\textsc{MatchMarginals}}
  \label{alg:match}
  \KwIn{$H$ and a vector $\bar z\in P_{\mathrm{ST}}(H)$.}
  \KwOut{Positive edge parameters $\lambda$.}
  Set $\tau$ and $s$ as in \eqref{eq:tolerance} and set
    $\lambda_e\gets 1$ for all $e\in E(H)$\;
  \While{some edge $e$ satisfies $|q_e(H;\lambda)-\bar z_e|>\tau$}{
    Choose an edge $e\in E(H)$ with $|q_e(H;\lambda)-\bar z_e|>\tau$\;
    \eIf{$q_e(H;\lambda)<\bar z_e-\tau$}{
      $\lambda_e\gets(1+s)\lambda_e$\;
    }{
      $\lambda_e\gets(1-s)\lambda_e$\;
    }
  }
  \KwRet{$\lambda$}\;
\end{algorithm}

\subsection{Deletion--Contraction Sampler}
\label{sec:sampler}

\begin{figure}[H]
  \centering
  \resizebox{\linewidth}{!}{%
    \begin{tikzpicture}[
      x=1cm, y=1cm,
      vertex/.style={circle, draw=black!75, fill=white,
        minimum size=4.2mm, inner sep=0pt, font=\scriptsize},
      merged/.style={draw=black!75, rounded corners=2pt, fill=black!7,
        minimum height=4.2mm, inner xsep=2.3pt, inner ysep=0pt,
        font=\scriptsize},
      ordinary/.style={black!60, line width=0.4pt},
      contract/.style={blue!45!black, line width=0.9pt},
      delete/.style={black!80, dashed, line width=0.8pt},
      edge label/.style={font=\scriptsize, fill=white, inner sep=0.65pt},
      panel/.style={font=\scriptsize},
      transition arrow/.style={black!60, -{Stealth[length=1.6mm]}, line width=0.45pt}
    ]
      \begin{scope}
        \node[vertex] (a1) at (0.12,0.05) {1};
        \node[vertex] (a2) at (0.12,1.08) {2};
        \node[vertex] (a3) at (0.99,0.56) {3};
        \node[vertex] (a4) at (1.87,1.08) {4};
        \node[vertex] (a5) at (1.87,0.05) {5};
        \draw[ordinary] (a1) -- (a3) (a2) -- (a3) (a2) -- (a4)
          (a3) -- (a4) (a3) -- (a5) (a4) -- (a5);
        \draw[contract] (a1) -- (a2);
        \node[panel] at (1,-0.43) {(a) Input};
      \end{scope}

      \begin{scope}[xshift=2.95cm]
        \node[merged] (b12) at (0.15,0.56) {$\{1,2\}$};
        \node[vertex] (b3) at (1.00,0.56) {3};
        \node[vertex] (b4) at (1.88,1.08) {4};
        \node[vertex] (b5) at (1.88,0.05) {5};
        \draw[ordinary] (b12) to[bend left=22] (b4);
        \draw[ordinary] (b3) -- (b4) (b4) -- (b5) (b5) -- (b3);
        \draw[ordinary] (b12) to[bend right=27]
          node[edge label, below] {$23$} (b3);
        \draw[delete] (b12) to[bend left=27]
          node[edge label, above] {$13$} (b3);
        \node[panel] at (1,-0.43) {(b) Contract $12$};
      \end{scope}

      \begin{scope}[xshift=5.90cm]
        \node[merged] (c12) at (0.15,0.56) {$\{1,2\}$};
        \node[vertex] (c3) at (1.00,0.56) {3};
        \node[vertex] (c4) at (1.88,1.08) {4};
        \node[vertex] (c5) at (1.88,0.05) {5};
        \draw[ordinary] (c12) to[bend left=22] (c4);
        \draw[ordinary] (c3) -- (c4) (c4) -- (c5) (c5) -- (c3);
        \draw[contract] (c12) -- node[edge label, above] {$23$} (c3);
        \node[panel] at (1,-0.43) {(c) Delete $13$};
      \end{scope}

      \begin{scope}[yshift=-2.02cm]
        \node[merged] (d123) at (0.2,0.56) {$\{1,2,3\}$};
        \node[vertex] (d4) at (1.87,1.08) {4};
        \node[vertex] (d5) at (1.87,0.05) {5};
        \draw[ordinary] (d123) -- (d5) (d5) -- (d4);
        \draw[ordinary] (d123) to[bend left=23]
          node[edge label, above] {$24$} (d4);
        \draw[contract] (d123) to[bend right=23]
          node[edge label, below] {$34$} (d4);
        \node[panel] at (1,-0.43) {(d) Contract $23$};
      \end{scope}

      \begin{scope}[xshift=2.95cm, yshift=-2.02cm]
        \node[merged] (e1234) at (0.45,0.56) {$\{1,2,3,4\}$};
        \node[vertex] (e5) at (1.88,0.56) {5};
        \draw[ordinary] (e1234) to[bend left=22]
          node[edge label, above] {$35$} (e5);
        \draw[contract] (e1234) to[bend right=22]
          node[edge label, below] {$45$} (e5);
        \node[panel] at (1,-0.43) {(e) Contract $34$};
      \end{scope}

      \begin{scope}[xshift=5.90cm, yshift=-2.02cm]
        \node[merged] (f12345) at (1,0.56) {$\{1,2,3,4,5\}$};
        \node[panel] at (1,-0.43) {(f) Contract $45$};
      \end{scope}

      \draw[transition arrow] (2.18,0.56) -- (2.52,0.56);
      \draw[transition arrow] (5.13,0.56) -- (5.47,0.56);
      \draw[transition arrow] (2.18,-1.46) -- (2.52,-1.46);
      \draw[transition arrow] (5.13,-1.46) -- (5.47,-1.46);
      \draw[black!26, line width=0.35pt] (8.35,1.34) -- (8.35,-2.63);

      \begin{scope}[xshift=8.75cm, yshift=-1.01cm]
        \node[vertex] (g1) at (0.12,0.05) {1};
        \node[vertex] (g2) at (0.12,1.08) {2};
        \node[vertex] (g3) at (0.99,0.56) {3};
        \node[vertex] (g4) at (1.87,1.08) {4};
        \node[vertex] (g5) at (1.87,0.05) {5};
        \draw[contract] (g1) -- (g2) (g2) -- (g3) (g3) -- (g4) (g4) -- (g5);
        \node[panel] at (1,-0.43) {(g) Output tree};
      \end{scope}
    \end{tikzpicture}%
  }
  \caption{A deletion--contraction path on five vertices. Read by rows
    for the edge selections $12,13,23,34,45$, where $ij$ denotes the
    original edge $\{i,j\}$. In panels~(a)--(e), the thick solid edge
    is contracted next and the dashed edge is deleted. Contracting
    $34$ and $45$ removes the resulting self-loops from $24$ and $35$,
    respectively.
    The output panel shows the selected edges on the original vertices.}
  \label{fig:deletion-contraction}
\end{figure}
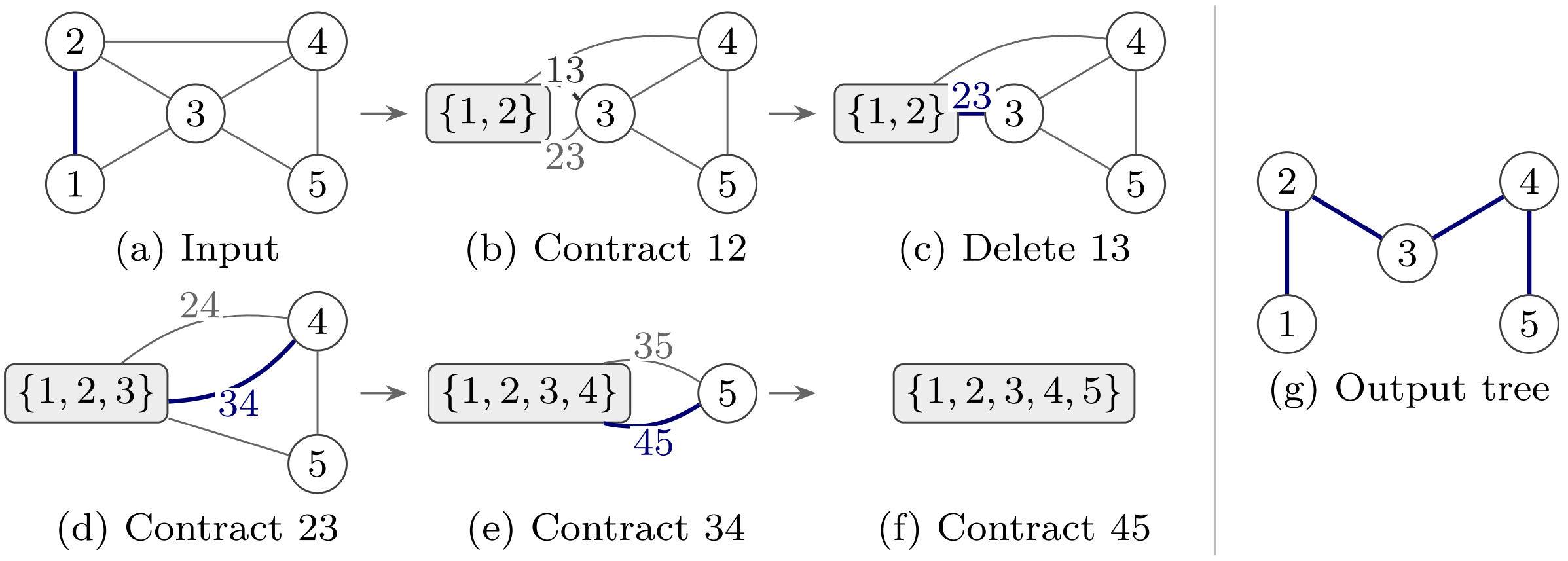

Starting from $J=H$, Algorithm~\ref{alg:sample} contracts the next edge $e$
with probability $q_e(J;\lambda)$ and otherwise deletes it.
Figure~\ref{fig:deletion-contraction} shows how the original edge identities
determine the output tree after a sequence of these operations.

\begin{algorithm}[H]
  \caption{\textsc{SampleTree}}
  \label{alg:sample}
  \KwIn{$H$ and positive parameters $\lambda$.}
  \KwOut{A spanning tree $T^{\mathrm{out}}$ of $H$.}
  $J\gets H$ and $F\gets\varnothing$\;
  \While{$|V(J)|>1$}{
    Choose the first remaining edge $e$ of $J$ in a fixed order\;
    \eIf{a Bernoulli trial with success probability $q_e(J;\lambda)$ succeeds}{
      $F\gets F\cup\{e\}$ and $J\gets J/e$\;
    }{
      $J\gets J-e$\;
    }
  }
  \KwRet{$T^{\mathrm{out}}=(V,F)$}\;
\end{algorithm}

\FloatBarrier
\subsection{Convergence and Marginals}
\label{sec:sampling-law}

For $\bar z\in P_{\mathrm{ST}}(H)$, define
\begin{equation}
\Psi(\lambda)=\ln M_\lambda(H)-\sum_{e\in E(H)} \bar z_e\ln\lambda_e .
\label{eq:potential}
\end{equation}
The potential is nonnegative, has initial value at most $m_H\ln 2$, and decreases
by at least $\tau^2/4$ per update (Proposition~\ref{prop:marginals} in
Appendix~\ref{mw:matching}). Hence Algorithm~\ref{alg:match}
terminates after at most $\lfloor4m_H\ln 2/\tau^2\rfloor=O(m_H^3n^2)$ updates.
Since each iteration evaluates at most $m_H+1$ determinants via
\eqref{eq:matrix-tree}, Algorithm~\ref{alg:match} runs in polynomial time.

\begin{lemma}[Output Distribution]
\label{lem:sampling-law}
Algorithm~\ref{alg:sample} always returns a spanning tree. For every
$T\in\mathcal{T}(H)$ and every $e\in E(H)$,
\[
\Pr[T^{\mathrm{out}}=T]=\frac{W_\lambda(T)}{M_\lambda(H)},
\qquad
\Pr[e\in T^{\mathrm{out}}]
=\frac{\lambda_e M_\lambda(H/e)}{M_\lambda(H)}=q_e(H;\lambda).
\]
In particular, the parameters from Algorithm~\ref{alg:match} give
$|\Pr[e\in T^{\mathrm{out}}]-\bar z_e|\le\tau$ for all $e$.
\end{lemma}

\begin{proof}
\emph{Feasibility.} A bridge $e$ of $J$ has $q_e(J;\lambda)=1$
(Section~\ref{sec:tree-law}) and is never deleted. Contracting an edge,
or deleting a non-bridge, preserves connectivity, so $J$ stays
connected. Contracting an edge removes any resulting self-loops, so
every contracted edge joins two distinct components of $(V,F)$, and $F$
stays acyclic. Each iteration removes an edge, and a connected $J$ with
$|V(J)|>1$ has an edge. Hence the loop stops within $m_H$ iterations with
$|V(J)|=1$, and $(V,F)$ is a spanning tree of $H$.

\emph{Output distribution.} For any $T\in\mathcal{T}(H)$, let
$H=J_0,J_1,\dots,J_k$ be the sequence of multigraphs along the execution
that outputs $T$, where iteration $i$ processes an edge $e_i$ of
$J_{i-1}$, the contracted edges are precisely those of $T$, and
$|V(J_k)|=1$.
By \eqref{eq:delete-contract} and \eqref{eq:tree-marginal},
the transition from $J_{i-1}$ to $J_i$ occurs with probability
\[
p_i =
\begin{dcases}
  \lambda_{e_i}\frac{M_\lambda(J_i)}{M_\lambda(J_{i-1})},
    & \text{if } e_i\in T\ (J_i=J_{i-1}/e_i),\\[1ex]
  \frac{M_\lambda(J_i)}{M_\lambda(J_{i-1})},
    & \text{if } e_i\notin T\ (J_i=J_{i-1}-e_i).
\end{dcases}
\]
Since $M_\lambda(J_0)=M_\lambda(H)$ and $M_\lambda(J_k)=1$, multiplying
over $i=1,\dots,k$ telescopes to
\[
\Pr[T^{\mathrm{out}}=T]
= \prod_{i=1}^{k} p_i
= \left(\prod_{e\in T}\lambda_e\right)
  \prod_{i=1}^{k}\frac{M_\lambda(J_i)}{M_\lambda(J_{i-1})}
= \frac{W_\lambda(T)}{M_\lambda(H)}.
\]

\emph{Edge marginals.} By the contraction correspondence in
Section~\ref{sec:tree-law},
\[
\Pr[e\in T^{\mathrm{out}}]
=\sum_{T\in\mathcal{T}(H),\,e\in T}\frac{W_\lambda(T)}{M_\lambda(H)}
=\frac{\lambda_e M_\lambda(H/e)}{M_\lambda(H)}=q_e(H;\lambda),
\]
and Proposition~\ref{prop:marginals} gives
$|\Pr[e\in T^{\mathrm{out}}]-\bar z_e|\le\tau$.
\end{proof}
\section{Analysis and Derandomization}\label{mw:guarantee}

The edge marginals of the tree sampled in Section~\ref{mw:rounding}
determine the expected degree at each vertex. We use the degree
distribution to lower-bound the expected internal weight by
$\tfrac7{10}\OPTint$. Computing the conditional weight after each
edge decision turns this expectation bound into a deterministic guarantee.

\subsection{Degree Decomposition}
\label{sec:degrees}

Let $T^{\mathrm{out}}$ be the tree returned by Algorithm~\ref{alg:sample}.
To estimate the probability that a vertex is a leaf, we factor the
generating polynomial of its degree.

\begin{lemma}[Vertex Degree Decomposition]
\label{mw:degree}
For each $v\in V$, let $r_v=\deg_H(v)$ and $k_v=\max\{1,r_v-1\}$. Then
$\deg_{T^{\mathrm{out}}}(v)\overset{\mathrm{d}}{=}1+\sum_{i=1}^{k_v}Y_{v,i}$,
where the $Y_{v,i}$ are independent Bernoulli variables with means $p_{v,i}$.
\end{lemma}

\begin{proof}
The multivariate generating polynomial
$\sum_{T\in\mathcal{T}(H)}\Pr_\lambda[T]\prod_{e\in T}t_e$
is real stable by the spanning tree result of Borcea, Br{\"a}nd{\'e}n, and Liggett~\cite[Section~3.4]{BBL09}.
Positive edge parameters replace $t_e$ by $\lambda_e t_e$ in
the stable spanning tree polynomial and divide by a positive constant.
Setting $t_e=t$ on $\delta_H(v)$ and $t_e=1$ elsewhere gives the
real-rooted polynomial $\mathbb{E}[t^{\deg_{T^{\mathrm{out}}}(v)}]$.
Its coefficients are nonnegative, so every root is nonpositive.
Each linear factor, normalized to have value one at $t=1$, has the form
$(1-p)+pt$ for some $p\in[0,1]$. This is the generating polynomial
of a Bernoulli variable with mean $p$.

Since $1\le\deg_{T^{\mathrm{out}}}(v)\le r_v$, one factor is $t$ and at
most $r_v-1$ nonconstant factors remain. Their product is the generating polynomial of
a sum of independent Bernoulli variables. Padding with variables of mean
zero gives exactly $k_v$ terms.
\end{proof}

\subsection{Weighted Cancellation}

Set $y_v=w_v\phi'(s_v)$ and give edge $uv$ weight $y_u+y_v$, its
coordinate in $\nabla F(z)$. If $M_G$ is the maximum spanning tree
weight for these edge weights, \eqref{mw:stationary} gives
$M_G\le\sum_v y_v\mu_v+\delta$.

For any subgraph of $H$ and any nonnegative weight threshold, apply
Lemma~\ref{mw:sparse} to the vertex set of each component of the edges
above the threshold. Their number is at most twice their graphic rank,
the number selected there by a maximum weight forest under Kruskal's
algorithm. Summing over successive weight levels shows that the total
edge weight is at most twice the maximum forest weight.

Each edge at a support leaf occurs in every tree of $H$. These edges
are distinct since $n\ge3$. Remove the support leaves, apply the
forest bound to the remaining connected graph or singleton, and add the
edges back. If $M_H$ is the maximum spanning tree weight on $H$, this gives
\[
 \sum_v r_v y_v
 \le 2M_H-\sum_{v:r_v=1}y_v
 \le 2\sum_v y_v\mu_v+2\delta-\sum_{v:r_v=1}y_v .
\]
Since $\max\{r_v,2\}-2\mu_v=k_v-2s_v-1$, we have proved
\begin{equation}
 \sum_v w_v\phi'(s_v)(k_v-2s_v-1)\le2\delta .
 \label{mw:cancellation}
\end{equation}

\subsection{Scalar Inequality}

If $k$ independent Bernoulli variables have total mean $s$, the
arithmetic--geometric mean inequality bounds the probability that at
least one succeeds from below by $f_k(s)=1-(1-s/k)^k$.
Put $\rho_{\mathrm I}=9013/10000$ and $\eta_{\mathrm I}=49/1000$.

\begin{lemma}[Scalar bound]\label{mw:scalar}
For every integer $k\ge1$ and every $s\in[0,k]$,
\[
 f_k(s)+\eta_{\mathrm I}\phi'(s)(k-2s-1)\ \ge\ \rho_{\mathrm I}\phi(s).
\]
\end{lemma}

The proof of Lemma~\ref{mw:scalar} combines analytic estimates with
the interval certificate in Appendix~\ref{mw:scalarproof}. 

\begin{proposition}[Expected Approximation Guarantee]\label{mw:expected}
For the parameters from Algorithm~\ref{alg:match} on $H$,
$\mathbb E_\lambda[w(I(T))]\ge\tfrac7{10}\OPTint$.
\end{proposition}
\begin{proof}
Let $\widehat s_v=\mathbb E_\lambda[\deg_T(v)]-1$.
Marginal matching gives $|\widehat s_v-s_v|\le r_v\tau\le\delta$ by Lemma~\ref{lem:sampling-law}.
By Lemma~\ref{mw:degree}, $v$ is internal with the probability that
at least one of $k_v$ independent trials succeeds. Their means $p_{v,i}$ sum to $\widehat s_v$.
Independence and the arithmetic--geometric mean inequality give
\[
 \Pr_\lambda[v\in I(T)]
 =1-\prod_{i=1}^{k_v}(1-p_{v,i})
 \ge 1-\left(1-\widehat s_v/k_v\right)^{k_v}
 =f_{k_v}(\widehat s_v).
\]
Both $\widehat s_v$ and $s_v$ lie in $[0,k_v]$: every tree on the
support uses between one and $r_v$ edges at $v$, and $\bar z$ is a convex
combination of such trees. As $0\le f_k'(s)\le1$ on this interval and
$\sum_v w_v=1$, replacing $\widehat s_v$ by $s_v$ costs at most
$\delta$ in the weighted sum. Applying Lemma~\ref{mw:scalar} and using
\eqref{mw:integer} and~\eqref{mw:cancellation} gives
\begin{align*}
 \mathbb E_\lambda[w(I(T))]
 &\ge \sum_v w_v f_{k_v}(s_v)-\delta\\
 &\ge \rho_{\mathrm I} F(z)-(1+2\eta_{\mathrm I})\delta\\
 &\ge \rho_{\mathrm I}(1-\mathrm{e}^{-3/2})\OPTint-(1+\rho_{\mathrm I}+2\eta_{\mathrm I})\delta .
\end{align*}
As $\OPTint\ge1/n$, the resulting approximation factor is at least
\[
 \frac{9013}{10000}(1-\mathrm{e}^{-3/2})-\frac{19993}{10^9}
 >\frac7{10}.
\]
Appendix~\ref{mw:scalarproof} verifies the last strict inequality.
\end{proof}

\subsection{Conditional-Expectation Derandomization}
\label{sec:derandomization}

Algorithm~\ref{mw:algorithm} decides each edge by comparing the
expected internal weight of the two possible continuations.
To compute these expectations, let $T$ have the distribution $\Pr_\lambda$
of Section~\ref{sec:tree-law}.
Let $F,D\subseteq E(H)$ be sets of included and excluded edges,
respectively. A tree $T'\in\mathcal{T}(H)$ is a \emph{completion} of $(F,D)$ if
$F\subseteq T'$ and $T'\cap D=\varnothing$. Write $\mid F,D$ for
conditioning on the event that $T$ is a completion of $(F,D)$.
The conditional tree mass is
\[
M(F,D)=\sum_{\substack{T'\in\mathcal{T}(H)\\
                       F\subseteq T',\ T'\cap D=\varnothing}}W_\lambda(T').
\]
A state is feasible if $M(F,D)>0$. For a feasible state, the conditional
expected weight is
$\Phi(F,D)=\sum_{v\in V}w_v\Pr_\lambda[v\in I(T)\mid F,D]$.

\begin{algorithm}[H]
  \caption{\textsc{MWIST-Round}}
  \label{mw:algorithm}
  \KwIn{A connected graph $G$ and nonnegative vertex weights $w$.}
  \KwOut{A spanning tree $T^{\mathrm{det}}$ of $G$.}
  \If{$n\le2$}{
    \KwRet{the unique spanning tree of $G$}\;
  }
  Set the weights of degree-one vertices to zero; if the remaining total
    is zero, return any tree. Otherwise normalize these weights to sum to one\;
  Compute $z$ satisfying \eqref{mw:stationary} and choose an extreme point
    $\bar z$ with the same degrees as in Section~\ref{mw:rounding}\;
  Let $H$ be the positive support of $\bar z$ and set
    $\lambda\gets$\textsc{MatchMarginals}$(H,\bar z)$\;
  $(F,D)\gets(\varnothing,\varnothing)$\;
  \ForEach{edge $e\in E(H)$}{
    Compute $M(F\cup\{e\},D)$ and $M(F,D\cup\{e\})$\;
    Replace $(F,D)$ by the branch with largest $\Phi$ among those
      with positive conditional mass, preferring inclusion on ties\;
  }
  \KwRet{$T^{\mathrm{det}}=(V,F)$}\;
\end{algorithm}

For disjoint $F,D$ with $(V,F)$ a forest, let $H_{F,D}$ be the multigraph
obtained by deleting $D$ and contracting $F$.
Its spanning trees correspond bijectively to completions of $(F,D)$, so
\begin{equation}
M(F,D)=\left(\prod_{e\in F}\lambda_e\right)M_\lambda(H_{F,D}).
\label{eq:conditional-partition}
\end{equation}
If $F$ contains a cycle or intersects $D$, then $M(F,D)=0$.

To compute the conditional expectation, we count completions in which $v$ is a leaf.

\begin{lemma}[Conditional Expectations]
\label{lem:conditional}
For every feasible state $(F,D)$, the value $\Phi(F,D)$ can be computed
in polynomial time using at most $1+2m_H$ determinant evaluations.
\end{lemma}

\begin{proof}
Every vertex has positive degree in a completion $T$ of $(F,D)$.
If $v$ is a leaf, its unique incident edge in $T$ is some
$e\in\delta_H(v)$, and $T$ excludes every edge in $\delta_H(v)\setminus\{e\}$.
These possibilities partition the completions in which $v$ is a leaf, so
\[
\Pr_\lambda[v\in I(T)\mid F,D]
= 1 - \frac{\sum_{e\in\delta_H(v)}
      M\bigl(F\cup\{e\},\,D\cup(\delta_H(v)\setminus\{e\})\bigr)}
    {M(F,D)}.
\]
Each conditional tree mass is $0$ for infeasible states and is evaluated
by \eqref{eq:conditional-partition} and \eqref{eq:matrix-tree} otherwise.
Thus computing $\Phi(F,D)$ takes at most
$1+\sum_{v\in V}|\delta_H(v)|=1+2m_H$ determinant evaluations.
Each determinant is computable in polynomial time.
\end{proof}

\begin{proof}[Proof of Theorem~\ref{thm:main}]
Section~\ref{mw:concave} treats $n\le2$. For $n\ge3$, connectivity of $H$ and
positivity of $\lambda$ give $M(\varnothing,\varnothing)=M_\lambda(H)>0$.
In any feasible state $(F,D)$, the completions partition according to
whether they contain the next edge $e$, so
\[
M(F,D)=M(F\cup\{e\},D)+M(F,D\cup\{e\})>0.
\]
At least one branch is feasible, and conditioning on this partition gives
\[
\Phi(F,D)=
\sum_{\text{feasible branches }(F',D')}
  \frac{M(F',D')}{M(F,D)}\,\Phi(F',D').
\]
The coefficients sum to one, so choosing the feasible branch maximizing
$\Phi$ in Algorithm~\ref{mw:algorithm} never decreases the
conditional expectation. After all $m_H$ decisions, the unique completion
is $T^{\mathrm{det}}=(V,F)$.
Lemma~\ref{lem:sampling-law} and Proposition~\ref{mw:expected} give
\[
w(I(T^{\mathrm{det}}))\ge\Phi(\varnothing,\varnothing)
=\mathbb{E}[w(I(T^{\mathrm{out}}))]
\ge\tfrac7{10}\OPTint .
\]
Restoring the original weight scale preserves the ratio. Computing the
fractional point and its sparse support takes polynomial time by
Appendices~\ref{mw:precision} and~\ref{mw:support}. The remaining
steps take polynomial time by Proposition~\ref{prop:marginals} and
Lemma~\ref{lem:conditional}.
\end{proof}

\section{A Fractional Cover for Maximum Leaf Spanning Tree}
\label{ml:pieces}

Root a spanning tree at an internal vertex. At a nonroot vertex the
first child raises its degree to two; each further child contributes
one to the sum $\sum_v(\deg_T(v)-2)_+$. Here $a_+=\max\{a,0\}$.
An edge variable for each child records the number of proposed
children, but not which children a rounding step can retain together.
We instead use a variable for a small rooted tree. Before constructing
this cover, we shorten chains on which no tree can branch. We also form
a core graph on the possible branch vertices, to be used for the
additional candidates in Section~\ref{ml:gain}.

\subsection{Chain Compression}

On a graph with at most two vertices or on a path, return the graph itself.
On a cycle, delete any edge to obtain an optimal spanning path.
Every other connected graph has a vertex of degree at least three.
A \emph{chain} runs between vertices of degree different from two and
has only degree-two vertices in its interior. We take each chain to be
maximal and allow its two endpoints to coincide. Replace each chain
having more than two internal vertices by a chain with the same endpoints
and exactly two internal vertices. The chains have disjoint interiors, and
the replacements preserve simplicity, including for chains that return to
their starting vertex.

\begin{lemma}[Leaf-preserving compression]\label{lem:mlst-compression}
A spanning tree of either graph can be converted to a spanning tree of
the other with the same number of leaves. Compression and restoration
can be performed in polynomial time.
\end{lemma}
\begin{proof}
A spanning tree omits at most one edge of a chain, since two omissions
disconnect the segment between them. On a chain with distinct endpoints,
retain the whole chain when it is intact. Otherwise match a missing
first, last, or interior edge with one of the same type in the replacement.
Each replacement has an interior edge. These choices preserve connectivity
between the endpoints and the degree contributed at each endpoint. They
also preserve the number of leaves in the chain interior, which is zero
for an intact chain, one for a missing end edge, and two for a missing
interior edge.

A returning chain must omit one edge. Its common endpoint retains one
chain edge if an end edge is omitted and two otherwise. The same rule
preserves this degree and the interior leaf count. In either direction the
reconstructed subgraph is connected, and replacing a chain changes its
vertex and selected-edge counts by the same amount. It is therefore a
tree, and the chain replacements give both conversions in polynomial time.
\end{proof}

\begin{lemma}[Leaf density]\label{lem:mlst-density}
If a connected graph $G$ has a vertex of degree at least three and all its
chains have at most two internal vertices, its optimum $K$ satisfies $n\le25K$.
\end{lemma}
\begin{proof}
Take a maximal family of $\ell$ vertex-disjoint three-edge stars. Let $X$
be the union of their vertex sets and $Z_0=N(X)\setminus X$.
Attach each vertex of $Z_0$ to $X$ by one edge, then extend the resulting
forest to a spanning tree $T$. The degree sum identity gives
\begin{equation}
  |L(T)|=2+\sum_{v\in V}(\deg_T(v)-2)_+ .
  \label{eq:mlst-leaf-identity}
\end{equation}
Each star center contributes at least one, so $\ell\le K-2$. The star
edges contribute $6\ell$ to the degree sum on the $4\ell$ vertices of $X$,
and the attachments contribute $|Z_0|$. Hence
\[
  |Z_0|-2\ell\ \le\ \sum_{v\in X}(\deg_T(v)-2)
       \ \le\ |L(T)|-2\ \le\ K-2 ,
\]
which gives $|Z_0|\le3K$.

By maximality, $G-X$ has maximum degree at most two, and each of its
components meets $Z_0$ by connectivity. If a vertex had distance at
least four from $Z_0$ in $G-X$, a shortest path to $Z_0$ would contain
consecutive internal vertices at distances three, two, and one. Each has
two neighbors on the path and none in $X$, so all three have degree two
in $G$, contrary to compression. A ball of radius three in $G-X$ has
at most seven vertices. Thus $n\le4\ell+7|Z_0|\le25K$.
\end{proof}

We alternate chain compression with the two-terminal diamond and blossom
reductions F1 and F2 of Bonsma and Zickfeld~\cite[Figure~25]{BZ07},
recording each operation until none applies. If a path, cycle, or graph
on at most two vertices is reached, solve it exactly and lift the tree.

\begin{lemma}[Reduction and leaf density]\label{ml:reduction}
Let $G$ be the reduced graph, let $K$ be its optimal leaf count, and
let $N$ be its number of vertices of degree at least three. Every
approximation factor in $[0,1]$ lifts from $G$ to the input graph.
On a nontrivial reduced instance, $n=|V(G)|\le25K$, and a spanning
tree with at least $(N+4)/3$ leaves can be constructed in polynomial time.
\end{lemma}

\begin{proof}
Lemma~\ref{lem:mlst-compression} preserves the leaf count in both
directions. Each of F1 and F2 decreases the optimum by one and its
reverse adds at least one leaf to any tree, by the constructive proof
of Bonsma and Zickfeld~\cite[Lemma~7]{BZ07}. If the reduced optimum
is $K$ and the tree has at least $\alpha K$ leaves, its lift therefore
has at least $\alpha K+1\ge\alpha(K+1)$ for $0\le\alpha\le1$.
Each reduction decreases the order. At termination Lemma~\ref{lem:mlst-density}
gives $n\le25K$. The remaining graph has neither a 2-necklace nor a
2-blossom. The constructive bound of Bonsma and Zickfeld~\cite[Theorem~1]{BZ07}
gives at least $(N+4)/3$ leaves under precisely this exclusion.
\end{proof}

\subsection{The Simple Core}

To count short cycles independently of subdivisions, we use a simple
graph $Q$ on the $N$ vertices of $G$ of degree at least three.
Join two distinct such vertices when they are the endpoints of a chain
with degree-two interior, including a single edge as a chain.
For each edge of $Q$ retain one representative chain in $G$.
For a tree $T$, define
$J(T)=\sum_v(\deg_T(v)-3)_+$, the branching in excess of degree three.

\begin{lemma}[Core comparison]\label{ml:core}
Every spanning tree of $Q$ lifts to a tree of $G$ with at least as many
leaves when $N\ge2$. Fix an optimal tree $T^*$ of $G$, let $\ell$
count its leaves of graph degree at most two, and let $u_H$ count core
vertices of tree degree two. Writing $J=J(T^*)$, we have
\[
  2K=N+2+\ell+J-u_H .
\]
When $N\ge3$, the total deficit $\sum_{v\in V(Q)}(3-\deg_Q(v))_+$
is at most $2\ell$. There is a comparison tree $S$ of $Q$ with
$|L(S)|\ge K-\ell$ and at most $u_H+\ell$ vertices of degree two.
\end{lemma}

\begin{proof}
Expand each core tree edge along its representative chain. Attach any
remaining vertices one at a time by an edge to the current tree. Each
attachment creates a new leaf and removes at most one. Conversely,
take the minimal subtree of $T^*$ containing the core vertices and
suppress the interior degree-two vertices on its chains. This yields
$S$. Each removed branch attached to a core vertex contains a distinct
low-degree leaf of $T^*$. Thus the total decrease in the degrees of
core vertices is at most $\ell$, and their original leaves stay leaves.
The tree identity counts $K-2-J$ vertices of tree degree at least
three. Together with $K-\ell$ core leaves and $u_H$ core vertices of
tree degree two they account for all $N$ vertices.

For the deficit, compare degrees before and after passing to $Q$.
A chain ending at a degree-one vertex loses one incidence at the core.
A returning chain loses two and must be broken in $T^*$, producing a
leaf in its interior. Simplifying $q$ parallel chains loses $2(q-1)$
incidences. At most one chain can be intact in $T^*$. If all have
interior vertices, each broken chain contributes a distinct interior
leaf. If one is a direct edge, an intact longer chain could be
replaced by that edge, with its interior reattached as a pendant path
at a nonleaf endpoint. At least one endpoint is a nonleaf since $N\ge3$.
This would add a leaf to $T^*$, so every longer chain is broken.
The leaves used for different charges are distinct, proving the bound.
\end{proof}

\subsection{Grouped Tree Pieces}

Set $B=10^{18}$. We solve the reduced graph exactly for $n\le B$.
On larger instances the algorithm will solve linear programs on $G$,
on $Q$, and on a graph obtained by contracting short cycles of $Q$.
Let $D$ denote any of these connected graphs and let $n_D=|V(D)|$.
Retain the identities of parallel edges after contraction so that a
chosen edge specifies an attachment in the original cycle.

For a choice of root $r\in V(D)$, a \emph{piece} $f$ is a nonempty
rooted tree in $D$, oriented from child to parent, with at most
$b=16+17(B-1)$ edges. It covers each vertex other than its own root.
A piece containing $r$ must have root $r$. At any other piece root,
at least one distinct neighbor in $D$ must be absent from its children,
leaving a possible parent. Let $\mathcal C_i$ be the pieces covering
$i$, let $J_f(v)$ be the children proposed for $v$ in $f$, and put
$k_f(v)=|J_f(v)|$. The piece masses form a fractional cover, with one
unit of parent assignments at every nonroot vertex and a bound on the
number of pieces in an integral cover. They satisfy
\begin{equation}\label{ml:cover}
 \sum_{f\in\mathcal C_i}y_f=1\quad(i\ne r),\qquad
 \sum_f y_f\le 1+\frac{n_D-1}{B},\qquad y_f\ge0 .
\end{equation}
The mass of pieces rooted away from $r$ bounds the cost of breaking
cycles. Denote it by $Y_r=\sum_{f:\,\operatorname{root}(f)\ne r}y_f$.

Splitting the children of one parent into several pieces can lose a
unit of branching at every split. To recover these units we give a
piece with at least sixteen children at that parent additional credit.
The two scores count branching beyond the first and second child,
respectively. Their coefficients are
\[
 \omega_1(k)=\begin{cases}(k-1)_+,&k<16,\\ k,&k\ge16,\end{cases}
 \qquad
 \omega_2(k)=\begin{cases}(k-2)_+,&k<16,\\ k,&k\ge16.\end{cases}
\]
At $v$, write $c_v$ for the mass of pieces proposing one or more
children and $z_v$ for the total fractional number of children.
The branching scores and their rounding coefficients are
\[
 \begin{aligned}
 c_v&=\sum_{f:\,k_f(v)>0}y_f, & z_v&=\sum_f k_f(v)y_f,\\
 W_v&=\sum_f\omega_1(k_f(v))y_f, & H_v&=\sum_f\omega_2(k_f(v))y_f,
 \end{aligned}
 \qquad \rho=\tfrac23,\quad \eta=\tfrac1{1800}.
\]
In particular $\sum_v z_v=n_D-1$. Section~\ref{ml:round} gives a
linear lower bound on rounded branching in terms of these quantities.
We maximize an appropriate sum of these lower bounds subject to
\eqref{ml:cover} for each choice of root.

\begin{lemma}[Grouped decomposition]\label{ml:grouped}
Every spanning tree $T$ rooted at an internal vertex of $D$ gives
an integral cover satisfying
\[
  \sum_v W_v\ge |L(T)|-1,\qquad
  \sum_v H_v\ge J(T),\qquad Y_r\le(n_D-1)/B .
\]
Each parent has at most one piece with between one and fifteen of its
children. The construction and the bound on $Y_r$ also hold for a leaf
root, in which case $\sum_v W_v\ge |L(T)|-2$.
\end{lemma}

\begin{proof}
Partition each parent's children into groups of sixteen with at most
one smaller group. Regard each group, together with its parent edges,
as a node of an auxiliary tree. Link a parent's groups in a chain.
Attach the first group of each nonroot parent to the group containing
its parent edge. Each auxiliary node carries at most sixteen edges
and has at most seventeen children.

Process the auxiliary tree from the leaves up. At each node combine
its group with the remainders returned by its children. Output their
union if it has at least $B$ edges, and otherwise return it to the
parent. Output the final nonempty remainder at the root. The groups
of a piece form a connected subtree of the auxiliary tree, so their
edges are connected in $T$. Each of the at most seventeen remainders
has at most $B-1$ edges. This proves the size bound $b$ and the count
in \eqref{ml:cover}. Each parent edge occurs exactly once. Every piece
root other than $r$ leaves its true parent outside its child set, and
every piece rooted away from $r$ has at least $B$ edges.

If $v$ has $h$ children in $T$, at most one of its positive groups
in the output pieces has size less than sixteen. Thus
$W_v\ge(h-1)_+$ and $H_v\ge(h-2)_+$. The sum of the first bound
counts $|L(T)|-1$ for an internal root and $|L(T)|-2$ for a leaf root.
The second bound dominates $(\deg_T(v)-3)_+$ at every vertex.
\end{proof}

Enumerating up to $b$ edges and a piece root gives $n^{O(B)}$
columns even on a quotient, whose edges come from the original simple
graph. The same bound covers enumeration of the roots and polynomial-time
solution of each linear program.
\section{Piece Ordering and Repair}\label{ml:round}

In this section $V$ denotes the vertex set of the graph $D$ to be rounded.
Fix a root $r$ and a solution $y$ of the piece cover
\eqref{ml:cover}. Every vertex other than $r$ must receive one parent.
An order of the positive pieces determines that parent even when
several pieces cover the same vertex. Parent choices made at different
vertices may form a cycle, so they do not by themselves give a tree.
Algorithm~\ref{ml:round-alg} is the rounding step common to all our
piece LPs. For its analysis, the reference order chooses the next
remaining piece with probability proportional to its mass. The
deterministic rule fixes this order by conditional expectations.

\begin{algorithm}[H]
 \caption{\textsc{Round-Piece-Cover}}\label{ml:round-alg}
 \KwIn{A graph $D$, root $r$, piece masses $y$, and the branching
 score specified for this candidate in Lemma~\ref{ml:repair}.}
 \KwOut{A spanning tree of $D$, expanded if cycles were contracted.}
 Fix the witnesses for the chosen score as below; start with an empty order\;
 \While{a positive-mass piece remains unordered}{
   Append a piece maximizing the conditional expected score,
   including the cycle-repair penalty (Lemma~\ref{ml:fix-order})\;
 }
 Give each vertex other than $r$ its parent edge from its first covering piece\;
 Delete one arc per directed cycle and extend the resulting forest to a spanning tree of $D$\;
 \If{$D$ was obtained by contracting cycles}{
   Expand each cycle using its original attachment edges and omit the cycle edge
   yielding the most leaves (Lemma~\ref{ml:ports})\;
 }
 \KwRet{the resulting tree}\;
\end{algorithm}

\subsection{Piece Ordering and Branching Score}
\label{sec:mlst-score}

To analyze the order, choose each successive piece with probability
proportional to its mass among the pieces still available. Equivalently,
attach an independent Poisson clock of rate $y_f$ to each positive
piece $f$ and order the pieces by their first rings. Write $\pi$ for
this random order. A vertex $i\ne r$ takes its parent from the earliest
piece that covers it. Let $N_v$ be the number of children assigned to
$v$ and put $S=\sum_{v\in V}(N_v-1)_+$.

Fix a vertex $v$. Let $\mathcal D$ be the family of positive pieces
active at $v$, and let $\mathcal C_i$ be the family of positive pieces covering $i$.
For any family $A$ write $\mu(A)=\sum_{f\in A}y_f$, so that
$\mu(\mathcal D)=c_v$ and $\mu(\mathcal C_i)=1$ for $i\ne r$. Write $m_f$ for
the number of children in $J_f(v)$ whose first covering piece is $f$.
Thus $N_v=\sum_{f\in\mathcal D}m_f$.

For $0<c_v<1$ the score records branching both within and across
pieces. Fix an ordered pair $(g,f)$ of distinct active pieces. Choose a
child $j\in J_g(v)$ and a set $P_{g,f}$ of one or two children in
$J_f(v)$ that $g$ does not cover. If $g$ is first in
$\mathcal D\cup \mathcal C_j\cup \mathcal C_i$, it is the earliest active piece at $v$
and assigns $j$ to $v$, so a subsequent first claim on $i$ by $f$
gives $v$ children from two distinct pieces. For $i\in P_{g,f}$ define
\begin{equation}
  E_i=\bigl\{g\text{ is first in }\mathcal D\cup \mathcal C_j\cup \mathcal C_i,\quad
             f\text{ is first in }\mathcal C_i\text{ after }g\bigr\}.
  \label{ml:gate-event}
\end{equation}
For each pair fix $j$ and $P_{g,f}$ maximizing the unconditional
probability of $\bigcup_{i\in P_{g,f}}E_i$. If no choice exists,
use the empty set of events. Let $\mathcal P_v(\pi)$ consist of the
ordered pairs for which this preselected union occurs. Define
\begin{equation}
 U_v=
 \begin{dcases}
   0, & c_v=0,\\
   N_v-1, & c_v\ge1,\\[0.6ex]
   \sum_{f\in\mathcal D}(m_f-1)_+ + |\mathcal P_v(\pi)|, & 0<c_v<1,
 \end{dcases}
 \qquad U=\sum_{v\in V} U_v .
 \label{eq:mlst-score}
\end{equation}

\begin{lemma}[Branching score]\label{lem:mlst-score}
Every piece order satisfies $U_v\le(N_v-1)_+$ for each $v$, and hence $U\le S$.
\end{lemma}
\begin{proof}
The inequality follows directly from \eqref{eq:mlst-score} for $c_v=0$
and $c_v\ge1$. Suppose $0<c_v<1$ and let $\ell$ count the pieces with
$m_f>0$. Their within-piece scores sum to $N_v-\ell$. Every successful
pair $(g,f)$ has the same first member, the earliest piece in
$\mathcal D$. This $g$ is first in $\mathcal C_j$ and assigns $j$ to $v$.
For some selected $i$, the piece $f$ is first in $\mathcal C_i$, since
$g\notin \mathcal C_i$ and no piece of $\mathcal C_i$ precedes $g$. Thus $f$ also assigns
a child to $v$. Each successful pair has a distinct second member, so
there are at most $(\ell-1)_+$ such pairs. If $\ell=0$ then $N_v=U_v=0$.
Otherwise $U_v\le N_v-\ell+(\ell-1)=N_v-1$.
\end{proof}

\subsection{Local Scoring Inequality}
Fix a parent $v$ with $0<d=c_v<1$ and an active piece $f$ of positive
mass. For nonempty $J\subseteq J_f(v)$, let $m_f(J)$ count the children
in $J$ first covered by $f$. The normalized score on $J$ is
\[
  \nu(J)=\frac{1}{y_f}\left(
     \mathbb E[(m_f(J)-1)_+]
     +\sum_{g\in\mathcal D\setminus\{f\}}\ 
       \max_{j,P}\Pr\!\left[\bigcup_{i\in P}E_i(g,f;j)\right]\right).
\]
Here $E_i(g,f;j)$ denotes the event in \eqref{ml:gate-event},
with $j\in J_g(v)$ and $P$ consisting of one or two children in $J$
that $g$ does not cover. A pair with no such choice contributes zero.
Restricting $J$ preserves the clocks and covering families. On the full
child sets, $\sum_{f\in\mathcal D}y_f\nu(J_f(v))=\mathbb E[U_v]$.

Define the required additional credit by arity,
\[
 a_k=\begin{dcases}
       0,&1\le k\le2,\\
       \eta(k-2),&3\le k\le15,\\
       \rho+\eta k,& k\ge16 .
     \end{dcases}
\]

\begin{lemma}[Local Scoring Inequality]\label{ml:local-arity}
For every such child set,
\begin{equation}\label{ml:arity-goal}
  \nu(J)+\frac{1}{9d}\ge\frac{7k-6}{9}+a_k .
\end{equation}
The normalized within-piece contribution alone is at least \(k-h_k\),
where \(h_k=\sum_{i=1}^k1/i\).
\end{lemma}

Appendix~\ref{ml:app} proves the lemma by first bounding the contributions
within and across pieces, and then considering the size of the child set.

\begin{remark}[Tightness of the Local First-Claim Analysis]\label{rem:mlst-tight}
On vertices $0,\ldots,5$, take the union of three pieces of mass $1/2$, with the following arcs directed toward root $0$.
\[
 A=\{1\to0,2\to0,4\to1,5\to1\},\enspace
 H=\{2\to0,3\to0,4\to2\},\enspace J=\{1\to0,3\to0,5\to3\}.
\]
Every nonroot has covering mass one.
Every arc decreases the vertex label, so every order is acyclic. Only $A$ offers children to parent $1$,
giving LP branching $1/2$. Both choose $A$ exactly when it is first among the three pieces.
The expected branching is $1/3$, exactly $2/3$ of the LP contribution.
Thus $\nu(\{4,5\})=2/3$, and \eqref{ml:arity-goal} holds with equality at $k=2$, $d=1/2$.
For the fixed $B$ of \eqref{ml:cover}, realize the same local example
in a complete graph by adding $B$ vertices on a common path directed
toward $0$ in both $A$ and $H$. Each new vertex has covering mass one,
the two enlarged pieces have at most $B+4$ edges, and their masses,
together with that of $J$, sum to $3/2\le1+(B+5)/B$. The parent
choices at $1$ are unchanged.
\end{remark}

\subsection{Local Scores}

High-degree centers and vertices on short cycles require different
linear lower bounds on the same branching score. Define
\(b_v=\rho W_v+(z_v-1)/9+\eta H_v\), with \(\rho=2/3\) and \(\eta=1/1800\).

\begin{lemma}[Ordinary scores]\label{ml:ordinary-score}
Each of \(0\), \(b_v\), and
\(\sum_{f\in\mathcal D}(k_f(v)-h_{k_f(v)})y_f\) is a lower bound
on \(\mathbb E U_v\). The alternative score \(N_v-1\) has mean \(z_v-1\)
and is at most \((N_v-1)_+\) in every order.
\end{lemma}

\begin{proof}
For \(0<c_v<1\), multiply the full-child inequalities in
Lemma~\ref{ml:local-arity} by \(y_f\) and sum over active pieces.
Their left-hand offset sums to \(1/9\), giving \(b_v\).
Their within-piece harmonic bound gives the third estimate, and
\(U_v\ge0\) in this case. For every \(c_v\),
\(\mathbb E N_v=z_v\) because \(f\) wins each child it offers with
probability \(y_f/\mu(\mathcal C_i)=y_f\). When \(c_v\ge1\), \(z_v-1\ge0\) and
\(\sum_{f\in\mathcal D}h_{k_f(v)}y_f\ge c_v\ge1\), giving the
harmonic estimate. The difference between \(z_v-1\) and the
unaugmented bound
\(\rho\sum_{f\in\mathcal D}(k_f(v)-1)y_f+(z_v-1)/9\) is
\[
 \frac29\sum_{f\in\mathcal D}(k_f(v)-1)y_f+\frac89(c_v-1).
\]
For \(k\le15\), \(2(k-1)/9\ge\eta(k-2)_+\).
For \(k\ge16\), \(2(k-1)/9\ge\rho+\eta k\), first at \(16\)
and then by successive differences. These cover the increments in
\(W_v,H_v\). For \(c_v=0\), \(z_v=W_v=H_v=0\) and \(b_v=-1/9\).
\end{proof}

At a nonroot vertex with three distinct neighbors, every admissible piece
offers at most two children. If the piece covers \(v\), its parent uses
one neighbor. If it is rooted at \(v\), the piece definition reserves
one neighbor. This permits a sharper score at a lightly used cycle vertex.

\begin{lemma}[Cycle vertex price]\label{ml:ring-price}
For such a vertex let \(w\) be the mass of its two-child pieces.
For \(\tau=1/150\) and \(\beta=16\tau/9\),
\[
 \mathbb E U_v\ \ge\ \rho w+(c_v+w-1)/9+\beta(1/2-\tau-c_v).
\]
\end{lemma}

\begin{proof}
Write \(c=c_v\). Here \(W_v=w,\ H_v=0,\ z_v=c+w\).
For \(c\ge1/2\) use Lemma~\ref{ml:ordinary-score}. For \(0<c\le1/2\)
the two-child calculation in Appendix~\ref{ml:app} gives
\(1/(2-a)+(c-a)/(2+c-a)\) per unit mass of a two-child piece,
where \(0\le a\le c\). Its derivative in \(a\) is nonpositive since
\((2+c-a)/(2-a)=1+c/(2-a)\le4/3<\sqrt{2}\).
Its minimum is \(1/(2-c)\). All other terms are nonnegative,
so \(\mathbb E U_v\ge w/(2-c)\), also valid at \(c=0\).
After subtracting \(b_v\) the coefficient of \(w\) is negative.
Substitute \(w=c\) to obtain the lower bound
\(2(2c-1)^2/[9(2-c)]\ge(4/9)(1/2-c)^2\).
Finally \(x^2\ge4\tau(x-\tau)\) at \(x=1/2-c\).
\end{proof}

\subsection{Cycle Repair}

To bound the number of edges removed by repair, mark \(v\ne r\) when
a piece rooted at \(v\) precedes all of \(\mathcal C_v\). Write \(Z\) for the
number of marks. On a quotient graph the repair must also preserve
pairs of physical ports on the selected squares.

\begin{lemma}[Repair and port witnesses]\label{ml:repair}
Suppose \(D_v\) is either \(U_v\) or \(N_v-1\).
The ordinary rounding constructs a tree with at least
\(1+\sum_v\mathbb E D_v-2Y_r\) leaves.
Suppose instead that \(s\) disjoint, pairwise nonadjacent induced
triangles and squares have been contracted, and \(O\) denotes the
ordinary vertices. At a nonroot square vertex, a piece with a parent
port and a child port of opposite parity specifies one such child
as its witness. Let \(V(y)\) be the sum of the piece masses over
these piece--square pairs. The rounding and expansion construct a tree
with at least
\begin{equation}\label{ml:port-value}
  1+s+\sum_{v\in O}\mathbb E D_v+V(y)/2-4Y_r
\end{equation}
leaves. Both bounds can be obtained deterministically.
\end{lemma}

\begin{proof}
Let $\rho_v$ be the mass of pieces rooted at $v$. For $v\ne r$ these
pieces are disjoint from $\mathcal C_v$, so the first piece in their union
with $\mathcal C_v$ marks $v$ with probability $\rho_v/(1+\rho_v)$.
Hence $\mathbb E[Z]=\sum_{v\ne r}\rho_v/(1+\rho_v)\le Y_r$, where $Y_r$
is the total mass rooted away from the global root. We do not require
its neighbors to choose it as their parent.

For $i\ne r$, let $t(i)$ be the position of its first covering piece.
The times cannot all coincide around a directed cycle, since that
would place every arc of the cycle in one rooted tree. Thus some cycle
arc $i\to v$ has $t(i)<t(v)$. The piece at $t(i)$ contains $v$ as the
parent of $i$ and precedes the first piece covering $v$, so $v$ must
be its root. Hence the cycle contains a marked vertex. Each vertex has
at most one outgoing arc, so directed cycles, including cycles of length
two, are vertex-disjoint. This gives $c_{\mathrm{cyc}}\le Z$.

After the $c_{\mathrm{cyc}}$ deletions, following parent arcs leads to one of $c_{\mathrm{cyc}}+1$
roots, counting $r$. The endpoints of an arc lead to the same root,
so each component is a tree. Deleting an arc reduces child surplus by
at most one. In the resulting forest $F$, the child surplus at each
nonroot equals $(\deg_F(v)-2)_+$, and at a root it exceeds this quantity
by at most one. Consequently $\sum_v(\deg_F(v)-2)_+\ge S-c_{\mathrm{cyc}}-(c_{\mathrm{cyc}}+1)$.
Adding edges between components can only increase this sum. The degree
sum identity for the completed tree gives
\[
 |L(T)|=2+\sum_v(\deg_T(v)-2)_+\ge 1+S-2c_{\mathrm{cyc}}\ge1+U-2Z
\]
by Lemma~\ref{lem:mlst-score}.
The same calculation applies to $\sum_v D_v$ in place of $U$:
each $D_v$ is at most $(N_v-1)_+$. Write $q=c_{\mathrm{cyc}}$.

For a witness with piece \(f\), square vertex \(v\), and child \(i\),
require \(f\) first in \(\mathcal C_v\cup \mathcal C_i\). Its probability is at least
\(y_f/2\), as the union has mass at most two.
This event assigns both physical edges specified by \(f\). At one
square at most one witness succeeds, because the first piece in
\(\mathcal C_v\) is unique. If \(A\) counts successful witnesses, then
\(\mathbb E A\ge V(y)/2\). A deleted arc can destroy a witness only at
one of its two endpoints, hence at least \(A-2q\) witnesses survive.
Completing the quotient forest keeps all surviving edges. The ordinary
vertices contribute degree surplus at least \(\sum_{v\in O}D_v-2q-1\),
by the same child and root count restricted to \(O\).
By Lemma~\ref{ml:ports}, expansion yields at least one additional
unit of degree surplus per contracted cycle and another for each
surviving square witness. The leaf count is at least
\(1+s+\sum_{v\in O}D_v+A-4Z\) in every order.
Lemma~\ref{ml:fix-order} attains the mean of each order score.
\end{proof}

\subsection{Conditional Expectations}
\label{sec:mlst-conditional}

Fix a prefix $\sigma$ of the piece order and write $\Pr_\sigma$ and
$\mathbb E_\sigma$ for probability and expectation given this prefix.
The remaining pieces are sampled in proportion to their masses. The
same relative-order distribution holds on every subset of the remaining pieces
by the independent-clock description.

For $H\subseteq A$, $g\in A\setminus H$, and $f\in H$, let
$E(A,H)$ denote the event that $g$ is first in $A$ and $f$ is first
subsequently in $H$. The first clock in $A$ belongs to $g$ with probability
$y_g/\mu(A)$. On this event the residual clocks of $H$ have their
original rates and are independent, so
\begin{equation}
  \Pr[E(A,H)]=\frac{y_g}{\mu(A)}\frac{y_f}{\mu(H)} .
  \label{eq:mlst-two-stage}
\end{equation}
For $E_i$ in \eqref{ml:gate-event} use
$A_i=\mathcal D\cup \mathcal C_j\cup \mathcal C_i$ and $H_i=\mathcal C_i$. The intersection of
two selected events is
\[
  E_{i_1}\cap E_{i_2}=E(A_{i_1}\cup A_{i_2},\, \mathcal C_{i_1}\cup \mathcal C_{i_2}),
\]
since their first member must be the same $g$ and their subsequent
first member must be the same $f$. Thus Table~\ref{tab:mlst-prefix}
applies to both single events and their intersection. Subtracting the
intersection probability from the sum of the two single probabilities
gives the exact union probability.

\begin{table}[htbp]
\centering
\caption{Conditional probability of a two-stage event given a piece-order prefix.}
\label{tab:mlst-prefix}
\begin{tabular}{@{}p{.39\linewidth}p{.54\linewidth}@{}}
\toprule
Pieces encountered in $\sigma$ & $\Pr_\sigma[E(A,H)]$\\
\midrule
No member of $A$ &
  $y_g y_f/(\mu(A)\mu(H))$.\\[.5ex]
A member of $A$, no member of $H$ &
  $y_f/\mu(H)$ if $g$ was first in $A$, zero otherwise.\\[.5ex]
A member of $H$ &
  One if $g$ was first in $A$ and $f$ first in $H$, zero otherwise.\\
\bottomrule
\end{tabular}
\end{table}

\begin{lemma}[Fixing the order]\label{ml:fix-order}
For each fixed feasible piece solution and each choice of scores in
Lemma~\ref{ml:repair}, the algorithm computes a piece order attaining
at least the expected score in time \(n^{O(B)}\).
\end{lemma}

\begin{proof}
In the first row of Table~\ref{tab:mlst-prefix}, both sets are
untouched. In the second row, the first member of $A$ is known and all
of $H$ remains. In the third row, both first members are known. In
particular, if the first piece in $A$ belongs to $H$, the probability
is zero since $g\notin H$. Applying the table to the empty prefix
evaluates every candidate witness choice, and applying it to $\sigma$
gives the expected number of successful preselected pairs.

For a fixed active piece $f$ at $v$ and nonempty $I\subseteq J_f(v)$, put
$C(I)=\bigcup_{i\in I}\mathcal C_i$. The piece $f$ obtains every child in $I$
exactly when it is first in $C(I)$. Inclusion--exclusion gives
\begin{equation}
 \mathbb E_\sigma[(m_f-1)_+]
 =\sum_{\substack{I\subseteq J_f(v)\\ |I|\ge2}}(-1)^{|I|}
       \Pr_\sigma[f\text{ is first in }C(I)] .
 \label{ml:within}
\end{equation}
Indeed, if $f$ obtains $m$ children, the subsets of those children
contribute $\sum_{\ell=2}^{m}(-1)^\ell\binom m\ell=(m-1)_+$.
When $\sigma$ misses $C(I)$, the conditional probability in
\eqref{ml:within} is $y_f/\mu(C(I))$. Otherwise the first
member is known. Single-child probabilities of this form also give
$\mathbb E_\sigma[N_v]$ by summing over $f\in\mathcal D$ and
$i\in J_f(v)$. For a mark at $v$, the first piece in the union of
$\mathcal C_v$ and the pieces rooted at $v$ determines the outcome. Until the
prefix meets this union, the mark probability is $\rho_v/(1+\rho_v)$.

For a labelled square witness at $v$ with piece $f$ and child $i$,
we also test whether $f$ is first in $\mathcal C_v\cup\mathcal C_i$.
This single-family event gives the conditional expected number of
successful square witnesses. Thus we can evaluate both order scores in
Lemma~\ref{ml:repair}, including the penalties for cycle repair.

Each piece has at most $b=16+17(B-1)$ edges and the LP has $n^{O(B)}$
columns. There are polynomially many ordered pairs, witness choices,
and candidate next pieces in this explicit representation. Each sum
in \eqref{ml:within} has at most $2^b$ terms. For an incomplete
prefix the conditional mean is the weighted average over candidate next
pieces, with weights proportional to their remaining masses. Appending
a maximizing piece at every step therefore gives the stated bound.
\end{proof}
\FloatBarrier
\section{A Leaf Guarantee above Two Thirds}\label{ml:gain}
Let $G$ be the reduced graph from Section~\ref{ml:pieces}, let $Q$ be
its simple core, and write $n=|V(G)|$, $N=|V(Q)|$. If $n\le B=10^{18}$,
solve $G$ exactly and undo the reductions. Otherwise construct the
candidates in Table~\ref{ml:candidates}. For each LP try every global
root and apply Algorithm~\ref{ml:round-alg}. Lift every candidate to
$G$, compare the actual numbers of leaves, and undo the initial reductions
on a tree with the most leaves.

Two choices determine which candidates to build. When $N\ge3$, choose a
maximal family of vertex-disjoint four-arm stars in $Q$ and assign each
neighbor outside their union to one adjacent vertex in the union.
After removing the stars, choose a maximal family of disjoint induced
triangles and squares with no edge between chosen cycles, all of whose
vertices have degree three in $Q$. Use the same family for the two
short-cycle LPs. Skip the core constructions if $N<3$ and the short-cycle
LPs if the family is empty.

\begin{table}[htbp]
\centering
\caption{Candidate trees for the leaf approximation.}\label{ml:candidates}
\begin{tabular}{@{}p{.20\linewidth}p{.74\linewidth}@{}}
\toprule
Graph & Candidate trees\\
\midrule
Reduced graph $G$ & Construct the tree of Lemma~\ref{ml:reduction}.
Round two covers: one with the ordinary score $b_v$ everywhere, the
other with score zero at vertices of graph degree at most two.\\
$G$, with specified stars & Lift the stars to $G$. Use the harmonic
score of Lemma~\ref{ml:ordinary-score} at four-arm centers in one LP,
and $z_v-1$ at centers with at least six assigned neighbors in another.
Use $b_v$ elsewhere.\\
Core $Q$ & Round the cover with the additional price of
Lemma~\ref{ml:ring-price} at nonroot vertices on the chosen cycles.\\
Contracted core & Keep the attachment labels when contracting the chosen
cycles. Use ordinary scores away from the cycles and the square-witness
term in \eqref{ml:port-value}; round and expand.\\
Core without the stars & Break the remaining short cycles, complete the
components to cubic graphs of girth at least five, and restrict their
trees to the original vertices before reconnecting them.\\
\bottomrule
\end{tabular}
\end{table}

\subsection{Four-Arm Stars}
Let $K$ be the optimum leaf count of $G$, and let $L$ be the largest
leaf count among the constructed trees of $G$. We will show that
at least one of them exceeds the local ratio $\rho=2/3$ by
$\varepsilon_0=2.5\times10^{-8}$. Write $\eta=1/1800$ for the
coefficient of $H_v$ in the ordinary score, and $t=n/B>1$. By
Lemma~\ref{ml:reduction}, $n\le25K$ and $3L\ge N+4$.

To measure how much each candidate can lose to the target, suppose that
$L<(\rho+\varepsilon_0)K$ and put $\xi=\varepsilon_0K+10t$. Fix an optimal tree
$T^*$, let $\ell$ count its leaves of graph degree at most two, and write
$J(T)=\sum_v(\deg_T(v)-3)_+$ and $J=J(T^*)$. For the ordinary candidate
we maximize $1-2Y_r+\sum_v b_v$, using the linear local score $b_v$ of
Lemma~\ref{ml:ordinary-score}. For any comparison tree $T$, take an internal
root. Then $\sum_v z_v=n-1$ in its grouped decomposition. By
Lemmas~\ref{ml:grouped} and~\ref{ml:repair}, the candidate guarantees
\begin{equation}
 L\ge \rho |L(T)|+2/9+\eta J(T)-2t .
 \label{ml:ordinary-gain}
\end{equation}
For a second candidate use the zero score at vertices of graph degree at
most two and $b_v$ elsewhere. Since $K\ge n/25>2$, we can root $T^*$ at
a branch vertex. Each low-degree vertex has at most one child, so its
grouped score is zero if it is internal and $-1/9$ if it is a leaf.
The new objective gains $\ell/9$ on this comparison. Consequently
\[
 J\le1800\xi,\qquad \ell\le9\xi .
\]
The core contains both the $K-\ell$ leaves of graph degree at least three
and the $K-2-J$ branch vertices of $T^*$. Thus $N\ge2K-2-\ell-J\ge3$,
using $\xi/K\le\varepsilon_0+250/B$ and $K>B/25$.
Let $S$ be the comparison tree of $Q$ from Lemma~\ref{ml:core}, and $u$
the number of its degree-two vertices. That lemma gives
$2K=N+2+\ell+J-u_H$ and $u\le u_H+\ell$, where $u_H$ counts vertices of
$Q$ having degree two in $T^*$. Since $N+4\le3L<2K+3\varepsilon_0K$,
\begin{equation}
 |L(S)|\ge K-\ell,\qquad u\le J+2\ell+3\varepsilon_0K\le1821\xi,\qquad
 N\ge 2K-2-\ell-J .
 \label{ml:core-gain}
\end{equation}

To bound the effect of high-degree vertices, take a maximal family of
vertex-disjoint four-arm stars in $Q$. Let $p$ count the stars, let $X$ be
their union, and set $N_X=N_Q(X)\setminus X$, $x=5p$, and $n_X=|N_X|$.
The graph $R=Q-X$ has maximum degree at most three by maximality.
We shall use
\begin{equation}
 x\le45045\xi,\qquad n_X\le5x+9\xi/2 .
 \label{ml:star-bounds}
\end{equation}
To force any batch of vertex-disjoint core stars in $G$, choose a
representative path for each arm and take its first edge at the center.
The paths have disjoint interiors, so the resulting stars are disjoint in
$G$. To add a missing arm $vu$ at center $v$ to a tree, remove the first
edge of the old path from $u$ to $v$. The degree of $u$ stays fixed and only
the degree of $v$ can increase. No previously forced arm is removed, since
$u$ is an arm endpoint in just this star. Thus each forced center costs at
most one original leaf, and forcing only internal centers preserves every
original leaf.

Let $I$ of the $p$ centers be internal in $T^*$. Forcing these $I$ stars
gives another optimal tree with $J(T)\ge I$. Equation~\eqref{ml:ordinary-gain}
gives $\eta I\le\xi$. Now solve an LP using the harmonic score of
Lemma~\ref{ml:ordinary-score} at all $p$ centers. Relative to $b_v$,
the grouped comparison gains $1/9$ per center and loses at most $5/9$
per internal center. Indeed, if $h_k=\sum_{i=1}^k 1/i$, the loss on a group
with $k$ children equals
\[
 d(k)=
 \begin{cases}
  \rho(k-1)+k/9+\eta(k-2)_+-(k-h_k),&1\le k<16,\\
  \rho k+k/9+\eta k-(k-h_k),& k\ge16 .
 \end{cases}
\]
On $1\le k<16$ its maximum is $d(4)=119/225<5/9$.
For $2\le k<15$ the successive difference is
$1/(k+1)-2/9+\eta$, and $d(1)<d(2)$. Also $h_{16}<7/2$ gives $d(16)<0$,
and the same difference is negative for $k\ge16$.
By Lemma~\ref{ml:grouped}, each internal center has at most one group with
fewer than sixteen children. Comparing with $T^*$ gives
$p/9-5I/9\le\xi$, hence $p\le9009\xi$.

To control $N_X$, assign each vertex of $N_X$ to one of its neighbors in $X$.
Let $k_i$ count the vertices assigned to $i\in X$. At each center with
$k_i\ge6$, use the score $z_i-1$ in place of $b_i$, retaining $b_v$ at
all other vertices. Force all the resulting disjoint stars in $T^*$.
If the resulting tree has $d$ children at such a center, then
$d\ge k_i-1$. The score $d-1$ exceeds
$\rho(d-1)_++(d-1)/9$ by at least $2(k_i-2)/9$.
At the other vertices the grouped score is at least
$\rho(d-1)_++(d-1)/9$. For an internally rooted tree
$\sum_v(d_v-1)_+=|L(T)|-1$. Charging $\rho$ for the one possible lost
leaf per star leaves at least $2(k_i-5)/9$ per center. Thus
$\sum_{k_i\ge6}(k_i-5)\le9\xi/2$. This establishes \eqref{ml:star-bounds}.

\subsection{Short-Cycle Prices}
In $R$ choose a maximal family of induced triangles and squares, all of
whose vertices have degree three in $Q$. Choose the cycles disjointly with
no edge between two chosen cycles. Denote their number by $s$ and their
vertex set by $P$. Call a square \emph{good} when two of its vertices have
degree three in $S$. Let $e$ count the other squares and $j$ the triangles.
These counts describe the comparison tree only. The algorithm uses the
same family in both of the following candidates and skips both when $s=0$.

Put $\tau=1/150$, $\beta=16\tau/9$, and $\Delta=L-\rho(K-\ell)<7\xi$.
The first candidate solves the LP on $Q$ with the additional linear price
$\beta(1/2-\tau-c_v)$ at each $v\in P$ other than the global root.
Lemma~\ref{ml:ring-price} justifies adding this price to $b_v$.
In the grouped decomposition of $S$, the children of a nonroot cycle vertex
belong to one group. Thus $c_v=1$ at its internal vertices and $c_v=0$ at
its leaves. In a triangle at most one vertex can have tree degree three.
In a square there can be at most two, and two must be adjacent. Otherwise
all edges of the cycle would lie in the tree. Hence the sum of
$1/2-c_v$ over the cycles earns at least $e+j/2-u$, before accounting
for the root. Omitting the root costs at most one in this sum.
Taking an internal root, applying the ordinary comparison to $S$, and
using $|P|\le4s$ and $N/B\le t$, we obtain
\begin{equation}
 \Delta\ge\beta(e+j/2-4\tau s-u-1)-3t .
 \label{ml:price-gain}
\end{equation}

\subsection{Port Witnesses}
The second candidate contracts each selected cycle to a single vertex.
To record how a quotient tree attaches to a cycle, call the incidence
of each cycle vertex with its unique external edge a \emph{port}.
Retain the port labels after contraction, even for parallel edges.
Around each square label the ports $0,1,2,3$ in cyclic order.

\begin{lemma}[Cycle expansion]\label{ml:ports}
Each contracted triangle or square contributes at least one to
$\sum_v(\deg_T(v)-2)_+$ when a quotient tree is expanded. A square
contributes two if both even and odd ports are used.
\end{lemma}
\begin{proof}
Expand the contracted vertex into its cycle and delete one cycle edge. Only
endpoints of the deleted edge whose ports are unused become leaves within
the expanded graph. For $d$ used ports this gives local branching surplus
$d-2$ plus the number of these leaves, by summing degrees on the cycle.
For triangles with one, two or three used ports the maximum leaf counts
are respectively two, one and zero. For squares with one, two adjacent,
two opposite, three or four used ports, the corresponding counts are
two, two, one, one and zero. Trying each cycle edge attains these values.
\end{proof}

For the contracted graph, let $O$ be the vertices outside the selected
cycles. At each contracted square, $V(y)$ counts, by piece mass, a
parent and child using opposite-parity ports, as in Lemma~\ref{ml:repair}.
Maximize the linear objective
\[
    1+s+\sum_{v\in O}b_v+\tfrac12 V(y)-4Y_r
\]
over the cover constraints \eqref{ml:cover}, where $Y_r$ is the mass
rooted away from the global root. Lemmas~\ref{ml:ordinary-score}
and~\ref{ml:repair} guarantee this many leaves after expansion.
To bound the optimum of this LP from below, compare with the tree $S$
of the simple core.

\begin{lemma}[Port comparison]\label{ml:port-comparison}
For $s>0$, the lifted candidate satisfies
\begin{equation}
 \Delta\ge s/6-(19/18)e-(7/18)j-u/9-2-5t .
 \label{ml:quotient-gain}
\end{equation}
\end{lemma}

The proof appears in Appendix~\ref{ml:port-exchanges}. Equation~\eqref{ml:price-gain}
gains for the same $e$ and $j$ that are charged in \eqref{ml:quotient-gain}.
Combining the bounds gives $s\le20100\xi$, as calculated in
Appendix~\ref{ml:gain-constants}. The bound also holds for $s=0$.

\subsection{High-Girth Completion}
The remaining candidate removes short cycles from $R$ to apply the
girth-five leaf bound of Mafuta, Mukwembi, Munyira and Rodrigues~\cite{Mafuta25}.
Initially $\sum_{v\in R}(3-\deg_R(v))\le2\ell+3n_X$ by
Lemma~\ref{ml:core}, since only vertices of $N_X$ lose neighbors and their
deficit can increase by at most three each. There are at most $1+n_X$
components of $R$. If $X$ is nonempty, each component contains its own
vertex adjacent to $X$.

Every triangle or square of $R$ meets $N_X$, a vertex of degree less than
three in $Q$, or the closed neighborhood of a chosen cycle. Otherwise,
the cycle, or a triangle cut off by a chord, could be added to the family.
This hitting set has at most $n_X+2\ell+8s$ vertices. While a short cycle
remains, delete one of its edges incident with the hitting set. Each
deletion preserves its component, and at most three deleted edges can
be charged to each vertex of the hitting set. The final total deficit is
at most $14\ell+9n_X+48s$.

For each unit of deficit attach a fresh Petersen graph with one edge
subdivided, joining its new vertex to the deficient vertex by a bridge.
Each completed component is simple, cubic and of girth at least five.
For a component with $n_0$ original vertices and $a_0$ attachments, Theorem~1
of Mafuta et al.~\cite{Mafuta25} constructs a tree with at least
$(2(n_0+11a_0)+4)/5$ leaves. Their construction grows the tree by successive
local expansions whose applicability can be tested in polynomial time
in a cubic graph. Each attachment meets the tree in ten internal
edges and one bridge. Its eleven vertices have degree sum $21$ and
maximum degree three, so at most six of them are leaves. Restriction to
the original vertices preserves their leaves for $n_0\ge2$. The surviving
branching surplus is at least $2n_0/5-8a_0/5-2$. The bound holds also for
$n_0=1$, when its right side is negative. Extend the union of the restricted
trees to a tree of $Q$ and lift it to $G$. Ordinary branching surplus
cannot decrease when edges are added. We have proved
\begin{equation}
 L\ge \frac25(N-x)-\frac85(14\ell+9n_X+48s)-2(1+n_X).
 \label{ml:girth-gain}
\end{equation}

\begin{proof}[Proof of Theorem~\ref{thm:mlst}]
Equations~\eqref{ml:core-gain} and~\eqref{ml:girth-gain}, together
with $L<(\rho+\varepsilon_0)K$, imply $2K/15<5{,}300{,}000\xi$ by
Appendix~\ref{ml:gain-constants}. But $n\le25K$ implies
\[
 5{,}300{,}000\xi
 \le 5{,}300{,}000\left(2.5\times10^{-8}+
                           \frac{250}{10^{18}}\right)K
 <\frac{2K}{15}.
\]
Thus some lifted candidate has at least $(\rho+\varepsilon_0)K$ leaves.
Undoing the reductions preserves this ratio. The algorithm enumerates
roots and pieces of at most $17B-1$ edges, solves linear programs
and uses the deterministic rounding of Lemma~\ref{ml:repair}. Cycle
selection, expansion and the two structural tree constructions take
polynomial time. The total time is $n^{O(B)}$ for the fixed $B=10^{18}$.
\end{proof}

\section*{Acknowledgments}
GPT-astra 6.2 provided the principal AI assistance for this work.
The accompanying \href{https://github.com/Zeoenoe/mwist-mlst-lean/blob/09a4c06c3b0b8e29c2d6dd1c84fccd5d14ec5f97/docs/revised-proof-map.md}{Lean~4 proof map}
identifies the parts of the MWIST and MLST proofs verified in Lean
and lists the remaining hypotheses. The
\href{https://github.com/Zeoenoe/mwist-mlst-lean/tree/f381369ea50caad27451a10ab8973c83614d7111}{formalization of the earlier guarantees}
is also available.
We take full responsibility for the correctness of the results in this paper. This is the first draft of the paper produced with AI assistance, and we will continue to revise it.

\clearpage
\appendix
\section{Deferred Proofs for MWIST}\label{mw:appendix}

We give the support-sparsity proof, the marginal-matching bound, the scalar
inequality, and the concave optimization method used in
Sections~\ref{mw:concave}--\ref{mw:guarantee}.
The scalar proof reduces the unbounded range of support
degrees to a compact interval calculation and three elementary estimates.

\subsection{Support Sparsity}\label{mw:support}

\begin{proof}[Proof of Lemma~\ref{mw:sparse}]
Restrict attention to the positive coordinates $E(H)$. For an edge set
$J$, let $r(J)=n-\kappa(V,J)$ be its graphic rank, where $\kappa$ counts
components including isolated vertices. The tree polytope can equivalently
be described by the inequalities $\bar z(J)\le r(J)$, nonnegativity, and
$\bar z(E(H))=n-1$~\cite{Edmonds71}. A set $J$ is tight if $\bar z(J)=r(J)$.
Submodularity of $r$ and additivity of $\bar z$ imply that tight sets are
closed under union and intersection.

Choose a maximal chain of tight sets
$\varnothing=F_0\subsetneq F_1\subsetneq\cdots\subsetneq F_d=E(H)$.
Every tight set $S$ is a union of chain differences. Indeed, if $S$
meets but does not contain $F_i\setminus F_{i-1}$, the tight set
$F_{i-1}\cup(S\cap F_i)$ lies strictly between consecutive chain sets.
Thus their rows span all tight rank rows.

Restrict these rows to any set of columns $J$. Each difference meeting
$J$ contains some $e\in J$ with $\bar z_e>0$. Tightness of $F_{i-1}$ implies
$r(F_{i-1}\cup\{e\})>r(F_{i-1})$. Its endpoints lie in distinct
components of $F_{i-1}$ and hence of $F_{i-1}\cap J$. Consequently
$r(F_i\cap J)>r(F_{i-1}\cap J)$, so at most $r(J)$ differences meet
$J$. The restricted tight rank rows have rank at most $r(J)$.

Take $J=E_H(U)\ne\varnothing$. Only $|U|$ vertex degree rows can meet
$J$, and their sum is twice the all-ones row on $J$, which is already a
tight rank row. The combined rank is therefore at most
$r(J)+|U|-1\le2|U|-2$. The active rows have independent columns on
$E(H)$, since a dependence would give a nonzero feasible perturbation
in both directions at $\bar z$. Their columns on $J$ are thus independent,
which proves $|J|\le2|U|-2$.
\end{proof}

To compute an extreme point of $Q(\mu)$, use a separate orientation for
each root $a\in V$. For edge $uv$, split $\bar z_{uv}$ into two nonnegative
arc variables $\beta^a_{uv},\beta^a_{vu}$ whose sum is $\bar z_{uv}$.
Require total incoming mass zero at $a$ and one at each other vertex.
Every tree can be oriented away from each root. Conversely, summing
all incoming masses gives $\bar z(E)=n-1$, and choosing a root in $U$ gives
$\bar z(E_G(U))\le |U|-1$. The projection is therefore $P_{\mathrm{ST}}(G)$.
Add the degree equations, successively maximize each edge coordinate,
and fix its attained value before the next optimization. The resulting
face of $Q(\mu)$ has a single point, which is an extreme point.
This solves at most $m$ polynomial-size linear programs.

\subsection{Marginal Matching}\label{mw:matching}

\begin{proposition}[Marginal Matching]
\label{prop:marginals}
For every $\bar z\in P_{\mathrm{ST}}(H)$, Algorithm~\ref{alg:match} returns
positive parameters $\lambda$ satisfying $|q_e(H;\lambda)-\bar z_e|\le\tau$
for every $e\in E(H)$. It performs at most
$N_{\mathrm{upd}}=\lfloor 4m_H\ln 2/\tau^2\rfloor=O(m_H^3n^2)$ updates and
runs in deterministic polynomial time.
\end{proposition}

\begin{proof}
Initially every tree has weight one, so the potential in \eqref{eq:potential}
is $\ln|\mathcal{T}(H)|\le m_H\ln 2$. Write $\bar z=\sum_T\alpha_T\chi^T$ as a
convex combination of tree incidence vectors. Substitution gives
\[
  \Psi(\lambda)=\sum_T\alpha_T\ln\frac{M_\lambda(H)}{W_\lambda(T)}
               =\sum_T\alpha_T\ln\frac{1}{\Pr_\lambda[T]}\ge0.
\]

Suppose an update sets $\lambda'_e=(1+\sigma)\lambda_e$ with
$\sigma\in\{s,-s\}$. The weights of trees containing $e$ are multiplied
by $1+\sigma$, so $M_{\lambda'}(H)/M_\lambda(H)=1+\sigma q_e(H;\lambda)$.
On $[-1/2,1/2]$, the function $\ln(1+\sigma)-\sigma+\sigma^2$ has
derivative $\sigma(1+2\sigma)/(1+\sigma)$, which is nonpositive on
$[-1/2,0]$ and nonnegative on $[0,1/2]$. Hence its minimum on
$[-1/2,1/2]$ is $0$ at $\sigma=0$, giving
$\ln(1+\sigma)\ge\sigma-\sigma^2$. Since $s=\tau/2\le1/2$, this and
$\ln(1+y)\le y$ (for $y>-1$) give
\[
\begin{aligned}
\Psi(\lambda')-\Psi(\lambda)
&=\ln(1+\sigma q_e(H;\lambda))-\bar z_e\ln(1+\sigma)\\
&\le \sigma(q_e(H;\lambda)-\bar z_e)+\bar z_e\sigma^2\\
&\le -s\tau+s^2=-\tau^2/4,
\end{aligned}
\]
where the last step uses $\bar z_e\le1$ and the sign of $\sigma$ for an edge
with $|q_e(H;\lambda)-\bar z_e|>\tau$.

The initial bound and nonnegativity of $\Psi$ allow at most
$\lfloor4m_H\ln 2/\tau^2\rfloor$ updates. The stopping condition then gives
the claimed marginal accuracy. Each scan computes at most $m_H$ edge
marginals by \eqref{eq:tree-marginal} and \eqref{eq:matrix-tree} in
polynomial time. Each parameter is a product of at most
$N_{\mathrm{upd}}$ rational update factors of polynomial bit length, so
the determinant computations also have polynomial bit complexity.
\end{proof}

\subsection{Scalar Certificate}\label{mw:scalarproof}

\begin{proof}[Proof of Lemma~\ref{mw:scalar}]
Write $Q_k(s)=f_k(s)+\eta_{\mathrm I}\phi'(s)(k-2s-1)-\rho_{\mathrm I}\phi(s)$.
For $k=1$, using $\phi(s)\le s$ and $\phi'(s)\le1$ gives
$Q_1(s)\ge(1-2\eta_{\mathrm I}-\rho_{\mathrm I})s=7s/10000$.
For $k\ge2$ and $s\le1/25$, the correction is nonnegative and
\[
 f_k(s)\ge1-\mathrm{e}^{-s}\ge s-s^2/2\ge49s/50\ge\rho_{\mathrm I}\phi(s).
\]
For $s\ge4$ and $k\ge s$, the correction is at least
$-\eta_{\mathrm I}(s+1)^2\mathrm{e}^{-s-s^2/2}$. Its magnitude in this lower bound
is at most $25\eta_{\mathrm I}\mathrm{e}^{-12}<1/100$, since the expression
decreases for $s\ge4$. Also $1-\mathrm{e}^{-s}>49/50$, since
$\mathrm{e}>8/3$ and $(8/3)^4>50$. Hence
$Q_k(s)>49/50-1/100-\rho_{\mathrm I}>0$.

It remains to check $1/25\le s\le\min\{k,4\}$. For $2\le k\le31$ use
$f_k$ itself. For $k\ge32$, it suffices to use $1-\mathrm{e}^{-s}$ in
place of $f_k(s)$ and $31-2s$ in place of $k-2s-1$. Both replacements
give lower bounds throughout the interval.

Here are the rational operations certifying the remaining intervals.
For $x\in[0,12]$ set $u=x/16$ and
$P_j(u)=\sum_{i=0}^j(-u)^i/i!$. Since $0\le u\le3/4$,
$0\le P_{25}(u)\le\mathrm{e}^{-u}\le P_{24}(u)$.
Round $P_{25}$ down and $P_{24}$ up to multiples of $2^{-80}$,
raise each to the sixteenth power, and round outwards once more.
Denote the resulting bounds on $\mathrm{e}^{-x}$ by $D(x),U(x)$.
The lower endpoint before exponentiation is positive because
$P_{25}(u)\ge1-u\ge1/4$.

On a test interval $[a,b]$ put $h(s)=s+s^2/2$, $d=k-2b-1$, and
\[
 p=
 \begin{cases}
  (1+b)D(h(b)),&d\ge0,\\
  (1+a)U(h(a)),&d<0 .
 \end{cases}
\]
For the tail use the index $k=32$. Since $\phi'$ decreases,
$\phi$ increases, and $f_k$ increases, a lower bound for the entire
interval is
\[
 \begin{cases}
  1-(1-a/k)^k,& k<32,\\
  1-U(a),&k=32
 \end{cases}
 \quad+\quad\eta_{\mathrm I} d p-\rho_{\mathrm I}\bigl(1-D(h(b))\bigr).
\]
Accept the interval if this number is at least $10^{-6}$, otherwise
bisect it and apply the same test to both closed halves. The table gives
the exact counts from \texttt{verification/mwist\_scalar.py}, starting
at $[1/25,\min\{k,4\}]$ for each index. All operations on endpoints,
powers, and Taylor coefficients use integers or rationals.
\begin{center}
\begin{tabular}{@{}lrr@{}}
\toprule
Indices & Accepted intervals & Maximum depth\\
\midrule
$2,3$ & 142 & 9\\
$4$ & 299 & 13\\
$5,6$ & 194 & 11\\
$7$ through $15$ & 201 & 8\\
$16$ through $31$ & 170 & 5\\
Tail & 9 & 4\\
\bottomrule
\end{tabular}
\end{center}
The $1015$ accepted intervals cover the compact domains.
\end{proof}

For the final ratio it suffices to use
$\mathrm{e}^{3/2}>\sum_{i=0}^7(3/2)^i/i!=321193/71680$.
Substituting this lower bound in the approximation factor gives
\[
 \rho_{\mathrm I}\left(1-\frac{71680}{321193}\right)
       -\frac{19993}{10^9}-\frac7{10}
 =\frac{44545288351}{321193000000000}>0 .
\]

\subsection{Concave Optimization}\label{mw:precision}

It remains to construct the point in \eqref{mw:stationary}.
For the vertex-edge incidence matrix $\mathsf A$, $\|\mathsf A\|^2\le\|\mathsf A\|_F^2=2m$.
Writing $a=s(s+2)$ gives
$|\phi''(s)|=a\mathrm{e}^{-a/2}\le2/\mathrm{e}<1$. Thus
$\|\nabla^2 F\|\le2m$ in the Euclidean norm. The squared diameter
of $P_{\mathrm{ST}}(G)$ is at most $2(n-1)$, so $C=4mn$ bounds the second-order
curvature along every feasible segment.

Start from any tree vector. Approximate every coordinate of $\nabla F(z)$
to accuracy $\delta/(8n)$, giving a vector
$\widetilde g$. Compute a maximum $\widetilde g$-weight spanning tree $S$
and let $D=\widetilde g\cdot(\chi^S-z)$. Since two points of $P_{\mathrm{ST}}(G)$
are at $\ell_1$-distance at most $2(n-1)$, the maximum true directional
derivative is at most $D+\delta/4$. If $D\le3\delta/4$, return $z$.
Otherwise the true derivative toward $S$ exceeds $\delta/2$. With
$\gamma=\delta/(2C)$, the feasible step
$z\leftarrow(1-\gamma)z+\gamma\chi^S$ increases $F$ by at least
$\gamma\delta/2-C\gamma^2/2=\delta^2/(8C)$.
Because $0\le F\le1$, at most $8C/\delta^2+1$ iterations suffice.

Each derivative $\phi'(s_v)$, and hence each gradient coordinate, can be
approximated to accuracy $\delta/(8n)$ in polynomial time, so the algorithm
returns a point satisfying \eqref{mw:stationary} in polynomial time.

\clearpage
\section{Deferred Proofs for MLST}\label{ml:app}

At a parent of active mass below one, joint survival of proposed
children measures the branching created inside a piece. The first
active piece can also contribute through a child of a later piece.
Together these terms give the vertex scores in Section~\ref{ml:round}.
We then count the ports retained in short-cycle exchanges and evaluate
the constants in the final leaf bound.

We use the notation of Lemma~\ref{ml:local-arity}: $0<d=c_v<1$ is the
active mass at $v$, $f$ is an active piece, $J$ is a nonempty set of
$k$ children offered by $f$, and $\nu(J)$ is its normalized score.

\subsection{Survival and Witnesses}\label{ml:split}

\paragraph{Within-piece surplus}
Let $M_t$ count the children in $J$ whose covering clocks have yet to
ring at time $t$. The within-piece contribution to $\nu(J)$ equals
\begin{equation}\label{ml:survival}
  \int_0^\infty \mathbb E[(M_t-1)_+]\,dt .
\end{equation}
Indeed, for every $I\subseteq J$ of size at least two, the probability
that $f$ is first to cover every child in $I$, divided by $y_f$, is
$1/\mu(\bigcup_{i\in I}\mathcal C_i)$. This is also the integral of the
probability that all of $I$ remain uncovered at time $t$. Summing with
coefficients $(-1)^{|I|}$ gives \eqref{ml:survival} by the
inclusion--exclusion formula in \eqref{ml:within}.

The identity
\[
  \mathbb E[(M_t-1)_+]=\mathbb E[M_t]-1+\Pr[M_t=0]
\]
shows how to lower-bound the integral. Split a clock that covers
several children into independent clocks of the same rate on disjoint
groups of those children. Each child keeps its covering rate, so
$\mathbb E[M_t]$ stays fixed. Condition on the other clocks. If the
remaining uncovered children occupy $\ell\ge1$ of these groups and all
lie in their union, the chance of covering them by time $t$ changes
from $p$ to $p^\ell$, where $p$ is the chance that the original clock
has rung. In every other case the chance is unchanged. Thus splitting
can only decrease \eqref{ml:survival}.

Here a piece covers $i$ whenever it contains $i$ as a nonroot vertex,
regardless of which parent it proposes for $i$. Among the active pieces,
let $a$ be the mass covering all of $J$, let
$s_i$ be the mass missing just child $i$, set $s=\sum_{i\in J}s_i$, and
write $r_2=d-a-s$ for the mass missing at least two children. Keep the
common clock of rate $a$ and split all other clocks into single-child
clocks. Then a set of $j$ children has covering rate $a+j(1-a)$.
Inclusion--exclusion gives the lower bound
\begin{equation}\label{ml:Fk}
  F_k(a)=\sum_{j=2}^k
     \frac{(-1)^j\binom{k}{j}}{j-(j-1)a}
\end{equation}
on the normalized within-piece surplus. Splitting the common clock as
well gives \(F_k(0)=k-h_k\). Indeed, the integral of
\(k\mathrm{e}^{-t}-1+(1-\mathrm{e}^{-t})^k\) is \(k-h_k\), since
\(\int_0^\infty[1-(1-\mathrm{e}^{-t})^k]\,dt
=\int_0^1(1-u^k)/(1-u)\,du=h_k\).

For $k\ge2$, keeping also the clocks missing just one child gives the bound
\begin{equation}\label{ml:Hk}
  H_k(a,s)=\sum_{j=2}^k
    \frac{(-1)^j\binom{k}{j}}{a+s+j[1-a-(1-1/k)s]} .
\end{equation}
After any retained clock rings, at most one child remains uncovered.
Conditional on none ringing by time $t$, the single-child clocks leave
the children independently uncovered with probabilities
$p_i=\exp[-(1-a-s+s_i)t]$. The conditional expected surplus is
$\sum_i p_i-1+\prod_i(1-p_i)$. Up to a constant, its dependence on
two coordinates $i,j$ is
\[
  (1-P)(p_i+p_j)+Pp_i p_j,\qquad P=\prod_{\ell\ne i,j}(1-p_\ell).
\]
At fixed $s_i+s_j$, averaging $s_i,s_j$ preserves $p_i p_j$ and
decreases $p_i+p_j$. The conditional surplus is therefore minimized
when every $s_i=s/k$. In that case the covering rate of any $j\ge2$
children is the denominator in \eqref{ml:Hk}.

Alternatively, keep the common clock and retain the overlap
$\varpi=\mu(\mathcal C_{i_1}\cap \mathcal C_{i_2})$ of one pair. Split all clocks outside the
common clock into single-child clocks, except that a clock covering both
members of the pair keeps them together. This gives the lower bound
\begin{equation}\label{ml:Pk}
  P_k(a,\varpi)=F_k(a)+\int_0^\infty
    \bigl(\mathrm{e}^{-(2-\varpi)t}-\mathrm{e}^{-(2-a)t}\bigr)
    \bigl(1-\mathrm{e}^{-(1-a)t}\bigr)^{k-2}\,dt .
\end{equation}
To see the difference from \eqref{ml:Fk}, condition on the common
clock being silent until $t$. Both members of the pair remain uncovered
with conditional probability $\mathrm{e}^{-(2-a-\varpi)t}$, compared with
$\mathrm{e}^{-2(1-a)t}$ after splitting. Since their individual probabilities
are unchanged, the probability of both being covered increases by the
same amount. Multiply by $\mathrm{e}^{-at}$ for the silent common clock and by
the conditional probability that all other children are covered. The
result is the change in $\Pr[M_t=0]$ displayed in \eqref{ml:Pk}.

\paragraph{Cross-piece scores}
Call each family tested for its first piece in
\eqref{ml:gate-event} a \emph{gate}. For every active $g$
missing a child $i\in J$, take any $j\in J_g(v)$
as its first child. The first gate $\mathcal D\cup \mathcal C_j\cup \mathcal C_i$ has
mass at most $2+d-a$, since $\mathcal D\cap \mathcal C_i$ contains the common
mass $a$. The second gate $\mathcal C_i$ has mass one. Summing the success
probability divided by $y_f$ over the eligible $g$ gives
\begin{equation}\label{ml:single}
  \text{normalized cross-piece score}\ \ge\ \frac{d-a}{2+d-a}.
\end{equation}
For a piece $g$ missing distinct $i_1,i_2\in J$, use the same first
child $j$ for both witnesses. Let $A_\ell=\mathcal D\cup \mathcal C_j\cup
\mathcal C_{i_\ell}$, $q_\ell=\mu(A_\ell)$, $q_{12}=\mu(A_1\cup A_2)$, and
$\varpi_{12}=\mu(\mathcal C_{i_1}\cap \mathcal C_{i_2})$. The common second gate for the
intersection of the two events has mass $2-\varpi_{12}$. The two-stage
calculation of Lemma~\ref{ml:fix-order} gives
\begin{equation}\label{ml:double}
  \frac{\Pr[E_{i_1}\cup E_{i_2}]}{y_g y_f}
   =\frac1{q_1}+\frac1{q_2}-\frac1{(2-\varpi_{12})q_{12}} .
\end{equation}
The intersection $A_1\cap A_2$ is the union of $\mathcal D$, $\mathcal C_j$,
and $\mathcal C_{i_1}\cap \mathcal C_{i_2}$. In particular,
$q_{12}\ge q_\star=\max\{q_1,q_2,q_1+q_2-d-1-\varpi_{12}\}$.
After substituting $q_\star$ for $q_{12}$, the right-hand side of
\eqref{ml:double} is nonincreasing in each $q_\ell$. Indeed, $q_\star$
has slope at most one in $q_\ell$ and $q_\star\ge q_\ell$, so the increase
from the last term per unit increase in $q_\ell$ is at most
$1/q_\ell^2$. Increasing $\varpi_{12}$ also decreases the lower bound.
Consequently, for $q\ge\max(q_1,q_2)$ and $\varpi_{12}\le \varpi\le1$,
\begin{equation}\label{ml:gate-bound}
  \frac{\Pr[E_{i_1}\cup E_{i_2}]}{y_g y_f}
   \ge \frac2q-\frac1{(2-\varpi)\max\{q,\,2q-d-1-\varpi\}} .
\end{equation}

\subsection{One and Two Children}

For $k=1$, $\nu(J)\ge0$ and $1/(9d)\ge1/9$.
For $k=2$, combine $F_2(a)=1/(2-a)$ with \eqref{ml:single}
and apply Cauchy--Schwarz to the first two summands in the bound
\[
  \nu(J)+\frac1{9d}\ \ge\
  \frac1{2-a}+\frac1{9d}+\frac{d-a}{2+d-a}
  \ \ge\ \frac{16/9+d-a}{2+d-a}\ \ge\ \frac89 .
\]

For the remaining arities we retain the excess above the base
coefficient \((7k-6)/9\), as required by \eqref{ml:arity-goal}.

\subsection{Three Children}
Let $\varpi$ be the largest covering mass shared by any pair in $J$ and put $\alpha=2-a$.
First suppose $\varpi\ge1/2$. Evaluating \eqref{ml:Pk} at $k=3$ gives
\[
 P_3(a,\varpi)=\frac{2}{\alpha}+\frac1{2-\varpi}-\frac1{3-a-\varpi}
          \ge\frac{2}{\alpha}+\frac23-\frac1{\alpha+1/2},
\]
since the expression increases with $\varpi$. By Cauchy--Schwarz,
$1/(9d)+(\sqrt2-1/3)^2/\alpha\ge2/(\alpha+d)$. Adding the single-witness
bound in \eqref{ml:single}, which equals $1-2/(\alpha+d)$, gives
\[
 \nu(J)+\frac1{9d}\ge
 \frac53+\frac{6\sqrt2-1}{9\alpha}-\frac1{\alpha+1/2}.
\]
Since $\alpha\le2$ and $\alpha/(\alpha+1/2)\le4/5$, the surplus
above $5/3$ is at least
$\big((6\sqrt2-1)/9-4/5\big)/2>1/1800$.
The last comparison follows, for example, from $\sqrt2>7/5$.

Now suppose $\varpi\le1/2$. Index $J$ by $1,2,3$. Let $s_i$ be the
active mass missing only child $i$, and put $r_2=d-a-s$ and $\upsilon=2a+s$.
The pair of children other than $i$ shares mass at least $a+s_i$,
so $3a+s\le3/2$. Also $a+s\le d\le1$, giving
$\upsilon\le\min\{1+a,3/2-a\}\le5/4$. In particular $a\le1/2$.

Retain the common clock and the three one-miss clocks, and split the
other clocks into singleton clocks. In this model, the union of the
covering clocks for the pair opposite $i$ has mass $\alpha-s_i$, and the
union for all three children has mass $3-\upsilon$. Inclusion--exclusion gives
the within-piece lower bound $\sum_{i=1}^3 1/(\alpha-s_i)-1/(3-\upsilon)$.
For a piece missing only $i$, the first witness gate has mass at most
$2+r_2+s_i$, since at most $r_2+s_i$ of the active mass misses $i$.
Combine its single-witness contribution with the increment
$1/(\alpha-s_i)-1/\alpha$. Cauchy--Schwarz gives, per unit of $s_i$,
\[
 \frac1{\alpha(\alpha-s_i)}+\frac1{2+r_2+s_i}
 \ge\frac{(1+1/\sqrt{\alpha})^2}{4-a+r_2}.
\]
For pieces missing at least two children, take the common gate bound
$q=\alpha+d$ and the overlap bound $1/2$ in \eqref{ml:gate-bound}.
Since $5/2+d-2a\ge \alpha+d$, we obtain $\nu(J)\ge I_3+sA_3+r_2 T_3$, where
\begin{align}
 I_3&=\frac{3}{\alpha}-\frac1{3-\upsilon}
     \ge\frac76+\frac{19a}{36}-\frac{s}{9}+\frac{3a^2}{8}
          -\frac{\upsilon^2}{15},\label{ml:app-three-I}\\
 A_3&=\frac{(1+1/\sqrt{\alpha})^2}{4-a+r_2}
     \ge\frac{13}{18}+\frac{7a}{24}-\frac{7r_2}{36},
          \label{ml:app-three-A}\\
 T_3&=\frac2{\alpha+d}-\frac{2}{3(5/2+d-2a)}
     \ge\frac{25}{36}-\frac d4+\frac{5a}{72}.
          \label{ml:app-three-T}
\end{align}
For \eqref{ml:app-three-I}, expand $3/(2-a)$ through degree two from
below and use
$1/(3-\upsilon)=1/3+\upsilon/9+\upsilon^2/[9(3-\upsilon)]$ with $3-\upsilon\ge5/3$.
For \eqref{ml:app-three-A}, the convex function $(1+1/\sqrt{2-a})^2$
has value $3/2+\sqrt2\ge26/9$ and derivative
$1/4+1/(2\sqrt2)\ge1/2$ at zero. Its tangent gives the lower bound $26/9+a/2$.
Multiplying the proposed lower bound on $A_3$ by $4-a+r_2$ gives
\[
 \frac{26}9+\frac{4a}9-\frac{r_2}{18}
 -\frac7{36}\left(r_2-\frac{5a}4\right)^2+\frac{7a^2}{576}
 \le\frac{26}9+\frac a2 .
\]
For \eqref{ml:app-three-T}, differentiation at fixed $d$ gives
$\partial_a T_3\ge2/[3(\alpha+d)^2]\ge2/27>5/72$. At $a=0$ the difference
between the two sides is
\[
 \frac{14-39d+31d^2+18d^3}{36(d+2)(2d+5)}>0,
\]
because $39^2<4\cdot14\cdot31$.

To sum \eqref{ml:app-three-I}--\eqref{ml:app-three-T}, set
$\zeta=s+a/2$ and $\delta_0=d/18-1/12$, and substitute $r_2=d-a-s$. Collecting
the terms gives
\[
\begin{aligned}
 \nu(J)\ \ge\ &
 \frac76+\frac{25d}{36}-\frac{d^2}{4}
 +\frac{(7d-3)a}{24}+\frac{\zeta^2}{8}+\delta_0\zeta\\
 &+\frac{11a^2+36as+4s^2}{1440}.
\end{aligned}
\]
The last summand is nonnegative, and
$\zeta^2/8+\delta_0\zeta=(\zeta+4\delta_0)^2/8-2\delta_0^2$. The resulting lower bound is affine in
$a$ for fixed $d$, so it suffices to check $a=0$ and $a=d$.
At each endpoint use
\[
 \frac1{9d}\ge\frac{2d_0-d+(d-d_0)^2}{9d_0^2}
 \qquad(d_0>0),
\]
whose two sides differ by $(1-d)(d-d_0)^2/(9d\,d_0^2)$.
Table~\ref{ml:three-endpoints} gives the resulting quadratics.
Completing the square gives respective minima $5/8784$ and $55/17856$,
both greater than $1/1800$. The same lower bound holds throughout
the interval by the affine dependence on $a$.

\begin{table}[htbp]
\centering
\caption{Endpoint bounds for three children.}
\label{ml:three-endpoints}
\begin{tabular}{@{}cccc@{}}
\toprule
$a$ & $d_0$ & Lower bound on $\nu(J)+1/(9d)-5/3$ & Numerator discriminant\\
\midrule
$0$ & $1/2$ & $(122d^2-114d+27)/648$ & $-180$\\
$d$ & $4/9$ & $(775d^2-615d+126)/1296$ & $-12375$\\
\bottomrule
\end{tabular}
\end{table}

\subsection{Four Children}
Put $\omega=a+s$, $q_0=2+d$, $F_0=23/12$, and $A_0=7/24$.
We first derive two lower bounds on the within-piece contribution,
\begin{equation}\label{ml:app-four-within}
 H_4(a,s)\ge F_0+\frac{4a}{9}+A_0\omega,
 \qquad
 P_4(a,\varpi)\ge F_0+\frac a2+D_4(\varpi),
\end{equation}
where $D_4(\varpi)=2/[(2-\varpi)(3-\varpi)(4-\varpi)]-1/12$.

For the first bound, set $\theta=\omega/(4-a-2\omega)$. Since $\omega\le1$ and $a\le1$,
we have $0\le \theta\le1/(2-a)\le1$. Partial fractions in \eqref{ml:Hk}
give
\[
 H_4(a,s)-F_0=\frac{23a}{12(4-a)}
    +\frac{2\omega}{3(4-a)^2}R(\theta),\qquad
 R(\theta)=\frac{(1+2\theta)(23-10\theta+3\theta^2)}{(1+\theta)(3+\theta)} .
\]
With $\psi=1-(1-\theta)^2/3\in[0,1]$, factorization gives
\[
 R(\theta)-7-(1-2\theta)\psi=
 \frac{\theta(1-\theta)^2(22-7\theta-2\theta^2)}{3(1+\theta)(3+\theta)}\ge0 .
\]
Since $1-2\theta\ge-a$, we have $R(\theta)\ge7-a$. Now
$16(7-a)-7(4-a)^2=a(40-7a)\ge0$, and $23/48>4/9$.
Substitution gives the asserted coefficients of $\omega$ and $a$.

For the second bound, subtract the values of the integral in
\eqref{ml:Pk} at overlaps $1$ and $\varpi$. Since
$(1-\exp(-(1-a)t))^2\le(1-\exp(-t))^2$ for $t\ge0$,
we obtain
\[
 P_4(a,1)-P_4(a,\varpi)\le P_4(0,1)-P_4(0,\varpi).
\]
At overlap one the paired children are covered simultaneously.
Removing one of them reduces the surplus by one while the pair is
uncovered. Its integrated survival probability is
$\int_0^\infty\exp(-t)\,dt=1$, and the remaining three children
give $F_3(a)$. Thus $P_4(a,1)=1+F_3(a)$. At $a=0$ the integral gives
$P_4(0,\varpi)=F_0+D_4(\varpi)$, since
\[
 \int_0^\infty\exp(-(2-\varpi)t)(1-\exp(-t))^2\,dt
 =\frac{2}{(2-\varpi)(3-\varpi)(4-\varpi)} .
\]
Finally, \eqref{ml:Fk} gives
\[
 F_3(a)-F_3(0)-\frac a2
 =\frac{a(1+7a-6a^2)}{6(2-a)(3-2a)}\ge0 .
\]
Combining the last three bounds proves \eqref{ml:app-four-within}.

For the cross-piece contribution, every piece missing at least one
child admits a single witness whose first gate has mass at most $q_0$.
For each unit of active mass missing two or more children,
\eqref{ml:gate-bound} improves the bound $1/q_0$ by at least
\[
 \frac{1}{q_0}-\frac1{(2-\varpi)(3+d-\varpi)}
 =\frac{1-\varpi}{q_0(2-\varpi)}
    \left(1+\frac1{3+d-\varpi}\right)\ge\frac{\gamma}{q_0},
 \qquad \gamma=\frac{5(1-\varpi)}{4(2-\varpi)}.
\]
The cross-piece term is therefore at least $[d-a+(d-\omega)\gamma]/q_0$.
If $d\le1/4$, then $\omega\ge a$ implies $4a/9+A_0\omega\ge a/2\ge a/q_0$.
Also $d/(2+d)+1/(9d)$ is decreasing on $(0,1/4]$, since
$18d^2\le(2+d)^2$ there. Its value at $1/4$ is $5/9$,
so $\nu(J)+1/(9d)\ge F_0+5/9=22/9+1/36$.

For $d>1/4$ we have $q_0\ge9/4$. Take a convex combination of
\eqref{ml:app-four-within} with weight $\alpha_4=32\gamma/21$ on the first
bound. Here $0\le \gamma\le5/8$ gives $0\le\alpha_4\le20/21$.
Both coefficients of $a$ are at least $1/q_0$, and
$\alpha_4 A_0\omega=4\gamma\omega/9\ge \gamma\omega/q_0$. After adding the cross-piece term, we
obtain
\[
 \nu(J)+\frac1{9d}\ge F_0+(1-\alpha_4)D_4(\varpi)
                     +(1+\gamma)\frac{d}{q_0}+\frac1{9d}.
\]
For $\zeta=d/q_0$, we have $1/(9d)=1/(18\zeta)-1/18$. The
arithmetic--geometric mean inequality therefore gives
$(1+\gamma)\zeta+1/(9d)\ge\sqrt{2(1+\gamma)}/3-1/18$. The surplus above $22/9$ is therefore at least
\[
 \frac{\sqrt{2(1+\gamma)}}3+(1-\alpha_4)D_4(\varpi)-\frac7{12}.
\]

Put $\kappa=\varpi/(2-\varpi)\in[0,1]$. Then $\gamma=5(1-\kappa)/8$ and
\[
 D_4(\varpi)-\frac{\kappa(13+5\kappa)}{72}
 =\frac{\kappa^2(1-\kappa)(7+5\kappa)}{72(6+5\kappa+\kappa^2)}\ge0 .
\]
The resulting lower bound is at least $G_4(\kappa)-7/12$, where
\[
 G_4(\kappa)=\frac{\sqrt{13-5\kappa}}6
         +\frac{\kappa(1+20\kappa)(13+5\kappa)}{1512}.
\]
Write $p(\kappa)=(36-7\kappa-\kappa^2)/10$. Its squared difference from
the radicand satisfies
\[
 100(13-5\kappa)-(36-7\kappa-\kappa^2)^2
 =4+4\kappa+23\kappa^2-14\kappa^3-\kappa^4\ge4 .
\]
Because $\sqrt{13-5\kappa}+p(\kappa)\le\sqrt{13}+18/5<29/4$,
the first summand in $G_4(\kappa)$ exceeds $p(\kappa)/6$ by at least $8/8700$.
For the remaining polynomial, substitution and $t_4=\kappa-1/4$ give
\[
\begin{aligned}
 7560\left(\frac{p(\kappa)}6+
   \frac{\kappa(1+20\kappa)(13+5\kappa)}{1512}-\frac7{12}\right)
 &=500\kappa^3+1199\kappa^2-817\kappa+126\\
 &=\frac92-\frac{495}4t_4+(1449+500\kappa)t_4^2\\
 &\ge\frac92-\frac{(495/4)^2}{4\cdot1449}>\frac32 .
\end{aligned}
\]
Hence the surplus above $22/9$ exceeds $8/8700+1/5040>1/900=2\eta$.

\subsection{Larger Child Sets}

For $k\ge5$, delete a uniformly chosen child to obtain $J'$.
Every witness choice for $J'$ is available for $J$. In
\eqref{ml:survival}, deletion lowers the surplus by one precisely
when the deleted child is uncovered and at least two children are
uncovered. Each child has covering rate one, so $\mathbb E[M_t]=k\mathrm{e}^{-t}$.
Upon first reaching a single survivor, its remaining covering time has
mean one by memorylessness. Thus $\int_0^\infty\Pr[M_t=1]\,dt\le1$ and
\[
  \nu(J)-\mathbb E_{J'}[\nu(J')]
  \ \ge\ \int_0^\infty\frac{\mathbb E[M_t]-\Pr[M_t=1]}{k}\,dt
  =1-\frac1k\int_0^\infty\Pr[M_t=1]\,dt
  \ \ge\ 1-\frac1k\ \ge\ \frac45 .
\]
For \(5\le k\le15\) the increment required by
\eqref{ml:arity-goal} is \(7/9+\eta<4/5\).
Induction from four children proves these cases. For \(k\ge16\), the
within-piece bound \(k-h_k\) already exceeds
\(7(k-1)/9+\rho+\eta k\). At \(k=16\), \(h_{16}=2436559/720720<7/2\)
gives the strict inequality. Its excess increases by
\(2/9-1/(k+1)-\eta>0\) per additional child. Adding \(1/(9d)\ge1/9\)
proves \eqref{ml:arity-goal}, completing Lemma~\ref{ml:local-arity}.
\subsection{Port Exchanges}\label{ml:port-exchanges}
We prove Lemma~\ref{ml:port-comparison} by modifying the comparison tree
before contraction. Each edge exchange that costs an exterior branch also
removes one of the ports that the quotient objective would have to pay for.

\begin{proof}[Proof of Lemma~\ref{ml:port-comparison}]
For a selected cycle of length $l$, let $b$ count its degree-three
vertices in $S$ and let $a+1$ count the components of the forest induced
on its cycle edges by $S$. To join two components, add a cycle edge between
them, follow the resulting tree path between its endpoints, and remove the
first edge on that path leaving the cycle. The path must leave the cycle
because the components were distinct. This exchange reduces the component
count by one, costs at most one unit of ordinary branching surplus and
removes one port of this cycle. The selected cycles are disjoint and
nonadjacent. The $a$ exchanges therefore leave every other selected cycle
and its ports unchanged. If $d$ ports remain used at this cycle, then
$d\le l-a$.

When every cycle is connected internally, contract them in the modified
tree to obtain a quotient tree $S'$. The quotient has at least two
vertices since every selected cycle has an exterior neighbor that lies
outside all selected cycles. Write $O$ for the ordinary vertices and $g$
for the number of good squares, so $s=g+e+j$. Summing the loss from
the exchanges and discarding the original branching on the cycles gives
\[
 \sum_{v\in O}(\deg_{S'}(v)-2)_+
 \ge |L(S)|-2-\sum_{\text{cycles}}(b+a).
\]
At a good square the two branch vertices must be adjacent, and their
incident cycle edges already connect the square. Thus $b=2$, $a=0$,
and $d=2+$ the number of degree-two vertices of $S$ on this square.
At least two used ports have opposite parity. For a nonroot good square,
the parent port has a child port of the other parity. All its children
occur in one group because their number is at most three. If that piece
lacks the parent edge, the square is its piece root. Each such exception
uses a distinct nonglobal-root piece. Losing at most one more square at
the global root, we obtain witness mass at least $g-1-t$ in the grouped
integer solution of Lemma~\ref{ml:grouped}.

For ordinary $v$, the grouped score has $W_v\ge(\deg_{S'}(v)-2)_+$.
Each contracted cycle of quotient degree $d$ has $d-1$ children, with one extra
child if it is the root. Subtracting their child counts from the total
$|V(S')|-1$ gives
\[
 \sum_{v\in O}(z_v-1)\ge\sum_{\text{cycles}}(2-d)-2 .
\]
By Lemmas~\ref{ml:ports} and~\ref{ml:repair}, the quotient objective
guarantees $1+s+\sum_{v\in O}b_v+V(y)/2-4Y_r$, where $V(y)$ is the
port witness mass before rounding. Use $Y_r\le t$, the preceding three
bounds and $|L(S)|\ge K-\ell$. After subtracting $\rho(K-\ell)$, the
constant term is at least $1-2\rho-2/9-1/2>-2$ and the coefficient of
$t$ is $-4-1/2>-5$. Each good square contributes at least
\[
 1-2\rho+\tfrac12+(2-d)/9=\tfrac16+(2-d)/9.
\]
Their last terms sum to at least $-u/9$. Each remaining cycle contributes
$1-\rho(b+a)+(2-d)/9$. Its loss relative to $1/6$ equals
\[
 \rho(b+a-2)+(d-2)/9+\tfrac12 .
\]
For a remaining square, $b=0$ allows $a\le3$, and $b=1$ implies
$a\le1$ because both edges at the branch vertex occur. With $d\le4-a$,
these give a loss of at most $19/18$. For a triangle, $b=0$ allows
$a\le2$, and $b=1$ forces $a=0$. With $d\le3-a$, the loss is at most
$7/18$. This proves \eqref{ml:quotient-gain}.
\end{proof}

\subsection{Constant Calculation}\label{ml:gain-constants}
The two short-cycle estimates bound the number of cycles through a single
linear combination. Substituting this bound into the high-girth estimate
fixes the final positive gain.

Let $\lambda_{\mathrm c}=19/18$. From \eqref{ml:price-gain} we have
$e+j/2\le4\tau s+u+1+(\Delta+3t)/\beta$.
Since $\lambda_{\mathrm c}/2\ge7/18$, inserting this bound into
\eqref{ml:quotient-gain} gives
\[
 (1/6-4\lambda_{\mathrm c}\tau)s
 \le(\lambda_{\mathrm c}+1/9)u+\lambda_{\mathrm c}+
       \lambda_{\mathrm c}(\Delta+3t)/\beta+\Delta+2+5t .
\]
With $u\le1821\xi$, $\Delta<7\xi$, and $1,t\le\xi/10$, this yields
\[
 \frac{s}{\xi}\le
 \frac{1821(\lambda_{\mathrm c}+1/9)+\lambda_{\mathrm c}/10+
       \lambda_{\mathrm c}(7+3/10)/\beta+7+2/10+5/10}{1/6-4\lambda_{\mathrm c}\tau}
 =\frac{60101175}{2992}<20100 .
\]
For $s=0$ the same bound holds directly. Next use
$L<(N+2+\ell+J)/3+\xi$, which follows from the identity in
Lemma~\ref{ml:core}. In \eqref{ml:girth-gain} the difference of the
coefficients of $N$ is $1/15$. Using $N\ge2K-2-\ell-J$ gives
\[
 \frac{2K}{15}
 <
 \frac25x+\frac85(14\ell+9n_X+48s)
 +2(1+n_X)+\frac25(2+\ell+J)+\xi .
\]
Put $A=45045$ and $D=5A+9/2$. By \eqref{ml:star-bounds},
$x\le A\xi$ and $n_X\le D\xi$.
Substituting these estimates, $\ell\le9\xi$, $J\le1800\xi$,
$s\le20100\xi$, and $1\le\xi/10$ gives
\[
 \begin{aligned}
 \frac{2K}{15\xi}
 &<\frac25 A+\frac85(14\cdot9+9D+48\cdot20100)
     +2(1/10+D)+\frac25(2/10+9+1800)+1\\
 &=\frac{131409707}{25}<5{,}300{,}000 .
 \end{aligned}
\]
\end{document}